\documentclass{article} %
\usepackage{iclr2027_conference,times}

\usepackage{amsmath,amsfonts,bm}

\def\eqref#1{equation~\ref{#1}}

\def\1{\bm{1}}

\DeclareMathAlphabet{\mathsfit}{\encodingdefault}{\sfdefault}{m}{sl}
\SetMathAlphabet{\mathsfit}{bold}{\encodingdefault}{\sfdefault}{bx}{n}

\usepackage{hyperref}
\usepackage{url}
\usepackage{booktabs}
\usepackage{xcolor}
\usepackage{xspace}
 \usepackage{graphicx}
 \usepackage{subcaption}

\newcommand{\compound}{\textsc{Compound}\xspace}

\providecommand{\prism}{\textsc{Prism}\xspace}
\providecommand{\wild}{\textsc{Wild}\xspace}
\providecommand{\sonicmaster}{\textsc{SonicMaster}\xspace}
\providecommand{\smonly}{\textsc{SonicMaster}-only}
\providecommand{\pending}[1]{\textbf{[#1]}}
\newif\iflisteningstudy
\usepackage{xcolor}
\newcommand{\rev}[1]{#1}
\hypersetup{hidelinks,allbordercolors={1 1 1}}

\title{Preference-Optimised Music Mastering\\ under Degradation Chains}

\author{Ambuj Mehrish$^{1}$, Abhinaba Roy$^{2}$, Dorien Herremans$^{2}$ \\
$^{1}$University of Venice, Italy \qquad $^{2}$Singapore University of Technology and Design, Singapore \\[4pt]
\href{https://www.seqai.io}{\raisebox{-0.28\height}{\includegraphics[height=1.5em]{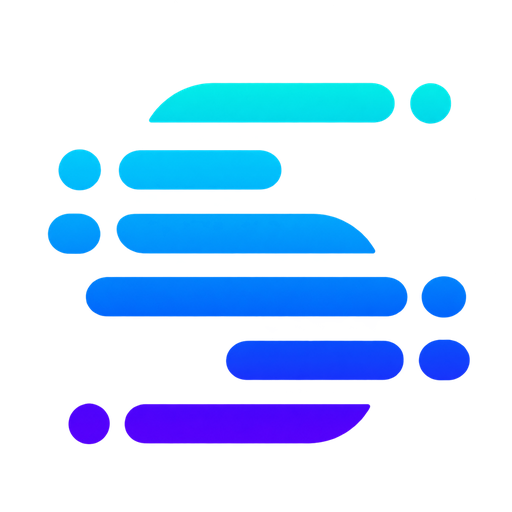}}\,%
\textbf{\textcolor{black}{Sequential}}\,\textbf{\textcolor[HTML]{1A9BEA}{AI}}}\quad \url{https://www.seqai.io}
}

\iclrfinalcopy
\begin{document}

\maketitle
\lhead{}\renewcommand{\headrulewidth}{0pt}

\begin{abstract}
Music reaches listeners through production, re-recording and distribution stages, and degradations accumulate along the way, several at once and in order. SonicMaster, the prior model for joint mastering and restoration, is trained mostly on single degradations and never on more than three, so it can succeed by correcting each artifact in isolation. We instead train on \emph{degradation chains} of one to eight degradations (mean 4.8, against 1.6) from 24 types, most of them drawn from six production scenarios, plus pass-through pairs that teach the model when to leave well-mastered music unchanged. On these chains we train \textsc{Prism}, an instruction-conditioned rectified flow from degraded to reference-master latents. Matching a reference alone does not ensure high production quality, so we refine it through a single offline round of preference optimization, ranking the model's own samples by predicted production quality (PQ) and mel-SSIM to the reference. On held-out chains, \textsc{Prism} improves mel-SSIM by $+0.112$ versus $+0.002$ and better preserves already-mastered inputs (0.98 vs.\ 0.82). Across 574 real low-production-quality releases it raises predicted PQ from $5.36$ to $5.87$, improving 79.3\% of tracks, against $+0.09$ for SonicMaster and $+0.32$ for the same architecture trained further on its original corpus. Ablations show that a model trained on the prior corpus barely improves on our chains, and that our advantage holds at every chain depth tested (one to five)\footnote{\href{https://msonic793.github.io/PRISM-Website/}{Demo}}.

\end{abstract}
\section{Introduction}
\label{sec:intro}
Music post-production modifies an audio through a sequential chain of audio effects \citep{zolzer2011dafx,katz2007mastering}. Audio quality may deteriorate throughout this process; for example, a home-mastered track can be over-limited, re-recorded on a mobile device in a reverberant environment, and subsequently uploaded at a low bitrate. Unlike deliberate production choices, this chain is accidental: it is not recorded, and no clean reference is available. We use \emph{mastering} for two parts of the task. \emph{Corrective} processing removes accumulated degradations such as noise or hum; noise reduction often starts a mastering session \citep{katz2007mastering}. \emph{Finishing} produces a technically sound master. We exclude creative decisions such as genre-specific loudness targets or stylistic colouration. Image and speech restoration also model degradation as a chain of stages\citep{zhang2021designing,wang2021real,serra2022universe,zhang2024urgent}. Order matters. For example, if a track is limited and then lossy-encoded, decoding can produce inter-sample peaks above the limit, which is why mastering uses a true-peak ceiling \citep{itu2023bs1770,aes2015td1004}. Each stage also limits what later stages can recover: once a codec discards high frequencies, no equaliser can restore them. Furthermore, these degradations often co-occur depending on the production context, resulting in poorly produced audio that exhibits multiple simultaneous degradations.

Prior methods address individual degradations such as clipping \citep{zaviska2021declipping}, band-limiting \citep{liu2024audiosr}, lossy-codec artifacts \citep{li2024apollo}, and distortion \citep{imort2022distortion,rice2023effectremoval}, which mastering engineers typically correct before finalization. SonicMaster \citep{melechovsky2025sonicmaster} simultaneously addresses restoration and mastering, whereas text-driven systems select effect parameters based on descriptive input \citep{chu2025text2fx,doh2025llm2fx}. Matched degraded and reference versions of the same music cannot be collected at scale, so mastering models, including ours, train on synthetic pairs. The degradation pipeline therefore defines the task. Existing music pipelines generate random chains of independently parameterized effects \citep{rice2023effectremoval,melechovsky2025sonicmaster}. The SonicMaster corpus assigns each clean clip four single, two double, and one triple degradation, so no example has more than three. A model can do well on such data by correcting each artifact on its own. We find that this does not transfer to our chains, at any depth (Section~\ref{sec:corpus-ablation}).  Another limitation is that matching a reference master does not guarantee high production quality. Reference-free quality predictors \citep{tjandra2025audioboxaesthetics} can assess production quality, but optimizing their scores may satisfy the predictor rather than the listener \citep{gao2023scaling}. Preference optimization \citep{rafailov2023dpo,wallace2024diffusiondpo} needs only a ranking of candidate outputs, so the score does not have to be differentiable. We rank the model's own outputs by production quality and reference fidelity together, so that gaining on one at the cost of the other is not rewarded.

We present \textsc{Prism}, an instruction-conditioned model that corrects compound degradations and produces a finished master without a separate repair stage. On held-out chains, it improves mel-SSIM by $+0.112$, compared with $+0.002$ for SonicMaster, while preserving already-mastered inputs at $0.978$ versus $0.821$. Across $574$ real releases, predicted Audiobox production quality~\citep{tjandra2025audioboxaesthetics} increases by $+0.509$, with $79.3\%$ of tracks improving. In a blind three-way listening study, ten listeners with mixing or mastering experience selected \textsc{Prism} in $70.7\%$ of judgements across fifteen tracks. On the ten held-out synthetic chains, it received $85\%$ of votes, compared with $8\%$ for SonicMaster and $7\%$ for AudioSR, and was the most-selected system on every item (Section~\ref{sec:listening}). Our contributions are threefold: \textbf{(1)} a synthesis pipeline with 24 degradation types, including eight absent from SonicMaster, arranged into chains of up to eight degradations through six production scenarios and signal-path ordering, with pass-through pairs teaching preservation; \textbf{(2)} mastering preference optimisation in one offline round using fixed candidate pairs and a preferred-sample likelihood anchor~\citep{pang2024iterative}; and \textbf{(3)} controlled comparisons using the same architecture that demonstrate gains at every tested chain depth, including single degradations, alongside instruction-based control over whether the model intervenes.
\section{Related work}

\paragraph{Restoration and mastering.}
Music restoration addresses declipping~\citep{zaviska2021declipping}, bandwidth extension~\citep{lee2021nuwave,mandel2023aero,moliner2024babe,liu2024audiosr,moliner2023cqtdiff}, codec restoration~\citep{li2024apollo}, historical recordings~\citep{moliner2023behmgan,moliner2024babe2,lemercier2024diffusionrestoration}, and effect removal~\citep{imort2022distortion,rice2023effectremoval,kandpal2022musicenhancement}, alongside speech restoration~\citep{liu2022voicefixer,koizumi2023miipher,richter2023sgmse}. Automatic mixing and mastering uses parameter estimation~\citep{deman2017tenyears,mimilakis2016mastering}, differentiable effects~\citep{engel2020ddsp,martinezramirez2021deepafx,steinmetz2021automix}, end-to-end neural mixing~\citep{martinezramirez2022automix}, reference-based style transfer~\citep{steinmetz2022deepafxst,koo2023mixingstyletransfer,vanka2024diffmst,steinmetz2024stito}, graph search~\citep{lee2024mixinggraphs}, and mastering-specific models~\citep{koo2022remastering,koo2025itomaster}. Parameter prediction is interpretable but limited by the available effects, while restoration alone does not target a finished master. SonicMaster~\citep{melechovsky2025sonicmaster} first combined these goals; \textsc{Prism} extends them to deeper chains.

\paragraph{Text control and degradation pipelines.}
Language guides effect-parameter optimisation~\citep{chu2025text2fx}, parameter prediction~\citep{doh2025llm2fx}, and effects-chain generation~\citep{doh2026llm2fxtools}, supported by conditioning mechanisms from instruction-guided editing~\citep{wang2023audit,han2023instructme,zhang2024musicmagus,manor2024zeta} and text-to-audio generation~\citep{liu2023audioldm,evans2024stableaudioopen,hung2025tangoflux}. These approaches realise a described sound; we correct an unobserved degradation chain. We exclude CLAP text--audio similarity~\citep{wu2023laionclap}, directly optimised by Text2FX, but retain audio-only CLAP-FAD. For degradation synthesis, speech corpora combine independently sampled noise, reverberation, and codecs~\citep{valentinibotinhao2016voicebank,maciejewski2020whamr,reddy2020dns}, while universal enhancement uses long randomised chains~\citep{serra2022universe,zhang2024urgent}. In image super-resolution, BSRGAN shuffles degradation stages~\citep{zhang2021designing}, and Real-ESRGAN repeats a fixed-order pipeline~\citep{wang2021real}. We extend music pipelines with deeper, production-ordered chains, additive and time-varying degradations, and pass-through pairs (Section~\ref{sec:synthesis}).

\paragraph{Preference optimisation.}
Direct preference optimisation learns from pairwise preferences without a separate reward model~\citep{rafailov2023dpo}, with extensions to diffusion~\citep{wallace2024diffusiondpo}, text-to-audio~\citep{majumder2024tango2,liao2024baton,hung2025tangoflux}; music generation has been aligned to human preferences with reinforcement learning~\citep{cideron2024musicrl} and steered at inference time~\citep{novack2024ditto}. Our automatically generated preferences combine no-reference production quality~\citep{tjandra2025audioboxaesthetics} with reference fidelity. To our knowledge, this is the first application to music mastering. Learned scorers are susceptible to over-optimisation, including in offline alignment~\citep{gao2023scaling,rafailov2024scalinglawsdaa}. Iterative on-policy methods refresh preference pairs but repeatedly optimise against the same scorer~\citep{guo2024onlineaifeedback,pang2024iterative}.

\section{Method}
\label{sec:method}

\subsection{Overview and Problem Setting}
\label{sec:overview}
Let $y^\star \in \mathbb{R}^{C \times T_s}$ denote an excerpt of a reference master with $C$ channels and $T_s$ samples at sampling rate $f_s$. A degradation chain is an ordered composition $D = f_T \circ \cdots \circ f_1$ of $T$ parametric operators, each drawn from a bank $\mathcal{F}$ of degradation types. Given the degraded signal $x = D(y^\star)$ and a natural-language instruction $c$, we seek a mastering model $\hat{y} = M(x, c)$ whose output approximates $y^\star$ (the corrective component) and has high production quality (the finishing component); we score the two separately (Section~\ref{sec:impl}). The problem differs from conditional generation in three ways. First, $D$ is unobserved and compound: several degradations are applied in sequence and none is identified at test time. Second, $D$ may be the identity ($T=0$), so the model must decide whether to intervene before deciding how. Third, $y^\star$ exists only when $D$ is synthesised. Instead of estimating $D$, we learn a transport from the degraded signal to the reference master in the latent space of a frozen autoencoder $\mathcal{E}$, with $z_{\mathrm{deg}} = \mathcal{E}(x)$ and $z^\star = \mathcal{E}(y^\star)$, both in $\mathbb{R}^{L \times d}$.

\begin{figure}
    \centering
    \includegraphics[width=0.85\textwidth]{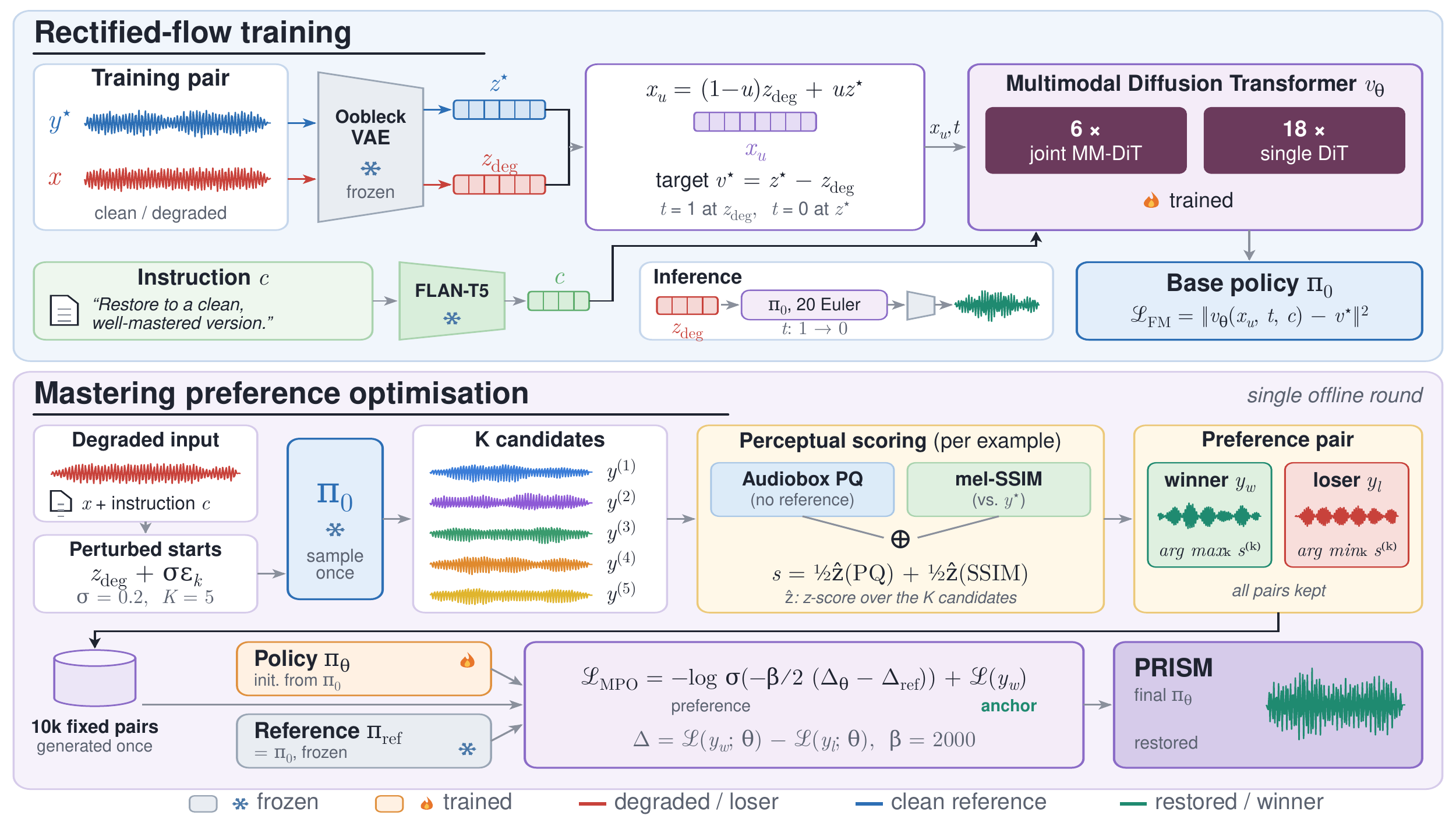}
\caption{Overview of \textsc{Prism}. (a)~Rectified flow from $z_{\mathrm{deg}}$ to $z^\star$ in a frozen autoencoder latent space, conditioned on a frozen FLAN-T5 instruction embedding, giving $\pi_0$. (b)~Mastering preference optimisation: $K$ candidates from perturbed starts are ranked by production quality and mel-SSIM to the reference; best and worst form a pair, drawn once from $\pi_0$, the frozen reference.}
    \label{fig:method}
\end{figure}
\subsection{Compound Degradation Synthesis}
\label{sec:synthesis}

Our pipeline composes 24 degradation types into ordered chains of one to eight types (mean $4.8$). The bank covers 15 \emph{mix and mastering} flaws, 5 \emph{re-recording} degradations, and 4 \emph{transfer and distribution} artefacts (Figure~\ref{fig:synthesis}, Table~\ref{tab:families}). Eight types are absent from SonicMaster: background noise, mains hum, automatic gain control, lossy-codec artefacts, dropouts, wow and flutter, harmonic saturation, and over-limiting. Our band-limiting cutoff also varies from $4$ to $16$\,kHz, rather than remaining fixed at $4$\,kHz. Parameters follow direct, inverse, or severity-independent mappings from a shared latent $s\sim\mathrm{Beta}(2,2)$ (Appendix~\ref{app:severity}); sampling $s$ independently per type shows that severity coupling does not explain the gains (Section~\ref{sec:corpus-ablation}).

Of the degraded examples, $70\%$ follow six production scenarios: phone recording at a gig, laptop recording across a room, cassette transfer, low-bitrate internet rip, amateur master, and call capture. Each specifies four to eight types, their order, and optional restrictions on parameter ranges (Table~\ref{tab:scenarios}). Scenario order can cross stage boundaries: cassette transfer places wow and flutter before hiss and hum; internet rip places codec band-limiting before re-compression and limiting; and call capture places far-end band-limiting before device coloration. These chains are unavailable under SonicMaster's sampling rule. The remaining $30\%$ randomly combine one to five types in mix and mastering~$\rightarrow$~re-recording~$\rightarrow$~transfer and distribution order. Quality checks reject negligible changes or destroyed content (Appendix~\ref{app:corpus}). Pass-through pairs constitute $15\%$ of all examples, teaching preservation by using the reference master as input; SonicMaster contains none.

Instructions come from a fixed bank generated once offline by a language model, indexed by scenario or type, severity, and register. Each example receives an engineer-style \emph{directive} and a listener-style \emph{freeform} description. Complete scenario chains receive scenario-level instructions; others name one or two applied degradations. Examples without matching instructions are excluded.

\subsection{Model and training}
\label{sec:model}
\label{sec:flow}
\label{sec:mpo}

The mastering model $v_\theta$ is a MM-DiT~\citep{esser2024scaling,shin2025exploring} conditioned on frozen FLAN-T5 instruction embeddings~\citep{chung2024flant5}. Its inherited audio-conditioning branch is zeroed at evaluation (Appendix~\ref{app:model}). Rectified flow transports degraded latents to reference latents along
\begin{equation}
  x_u=(1-u)z_{\mathrm{deg}}+uz^\star,
  \qquad v^\star=z^\star-z_{\mathrm{deg}},
  \label{eq:flow}
\end{equation}
by minimising $\mathbb{E}\|v_\theta(x_u,1-u,c)-v^\star\|_2^2$. Starting from $z_{\mathrm{deg}}$ anchors generation to the input track. Pass-through pairs have the exact target $v^\star=0$, which the learned field approximates. We sample $u$ equally from $\mathcal U(0,1)$ and $p(u)\propto1-u$, emphasising the degraded end. Every example includes an instruction and inference uses $N$ Euler steps from $z_{\mathrm{deg}}$, followed by decoding. Paired evaluation uses decoded reference latents to exclude autoencoder reconstruction error (Section~\ref{sec:impl}).

\paragraph{Mastering preference optimisation.}
MPO refines the supervised model in one offline round using ranked outputs from synthetic training chains. Since integration is deterministic, we generate diverse candidates from perturbed starts:
$z^{(k)}=\Phi(z_{\mathrm{deg}}+\tau\epsilon_k,c;\theta_0)$,
where $\epsilon_k\sim\mathcal N(0,I)$, $\Phi$ integrates the learned field, $K=5$, and $\tau=0.2$ (Appendix~\ref{app:mpo}). We rank decoded candidates $y^{(k)}$ by combining reference-free Audiobox production quality (PQ) with reference mel-SSIM:
\begin{equation}
  s^{(k)}
  =\tfrac12\hat z\!\left(\mathrm{PQ}(y^{(k)})\right)
  +\tfrac12\hat z\!\left(\mathrm{SSIM}(y^{(k)},y^\star)\right),
  \label{eq:score}
\end{equation}
where $\hat z$ standardises each metric within the candidate set. The two scores balance production quality and fidelity: PQ alone does not ensure content preservation, while fidelity alone does not ensure perceptual improvement. The highest- and lowest-scoring candidates form the winner--loser pair $(z^w,z^l)$, and all pairs are retained. Appendix~\ref{app:mpo} reports raw score gaps, since standardised gaps reflect within-set variation rather than absolute differences.

\paragraph{Objective and offline training.}
Both candidates share $z_{\mathrm{deg}}$, $c$, and a sampled $u$. For candidate $z$, define $x_u=(1-u)z_{\mathrm{deg}}+uz$, $v^\star=z-z_{\mathrm{deg}}$, and $\mathcal L(z;\theta)=\|v_\theta(x_u,1-u,c)-v^\star\|_2^2$. With $\Delta_\theta=\mathcal L(z^w;\theta)-\mathcal L(z^l;\theta)$ and $\Delta_{\mathrm{ref}}$ its frozen-reference counterpart, we minimise
\begin{equation}
  \mathcal L_{\mathrm{MPO}}
  =-\log\sigma\!\left(-\tfrac{\beta}{2}(\Delta_\theta-\Delta_{\mathrm{ref}})\right)
   +\mathcal L(z^w;\theta),
  \label{eq:mpo}
\end{equation}
where $\sigma$ is the logistic function and $\beta=2000$. The Diffusion-DPO term~\citep{wallace2024diffusiondpo} rewards relative improvement, while the preferred-sample anchor~\citep{pang2024iterative} discourages improvement solely by worsening the loser. We generate and rank candidates once for $10{,}000$ training examples under the supervised policy $\pi_0$, which also initialises the policy and serves as the frozen reference, $\pi_{\mathrm{ref}}=\pi_0$. Training uses fixed pairs for $2{,}500$ steps with audio conditioning zeroed (Appendix~\ref{app:mpo}). This offline setup and anchoring limit, but do not eliminate, scorer over-optimisation~\citep{rafailov2024scalinglawsdaa}. We report the final checkpoint without selection on \textsc{Wild}. Although $K$, $\tau$, and $\beta$ were not chosen on \textsc{Wild}, the learning-rate schedule followed a gentler pilot also evaluated on it (Appendix~\ref{app:frontier}).
\section{Experiments and Results}
\label{sec:experiments}

\paragraph{Data, splits and baselines.}
We train on the union of two paired corpora: the synthesis
of Section~\ref{sec:synthesis} applied to JamendoMaxCaps~\citep{roy2025jamendomaxcaps},and the
released \sonicmaster corpus \citep{melechovsky2025sonicmaster} at its published split (Appendix~\ref{app:composition}). Reference masters score at least $7.5$ on Audiobox Aesthetics production quality, a proxy rather than a claim of professional mastering; the remaining pool filters are in Appendix~\ref{app:corpus}. Our corpus is split artist-disjointly, and released-corpus rows whose source track falls in our validation or test split are dropped from training. The released corpus carries no artist identifiers, so artist overlap across the two corpora cannot be excluded. Table~\ref{tab:evalsets} lists the five evaluation sets. Four are paired and measure correction and preservation. The fifth, \wild, holds 574 real low-production-quality releases and is the only test of whether what is learned from synthetic degradations transfers to real ones; its tracks were selected at production quality at most $5.5$ on a centred $60$\,s excerpt and scored on a different $30$\,s one, so some score above $5.5$, and a track is included only if its artist is absent from our reference pool, since same-artist tracks often share a room and a mastering chain. \wild is not genre-filtered (Appendix~\ref{app:wild-genre}). We compare against a static DSP mastering preset, Text2FX
\citep{chu2025text2fx}, LLM2Fx \citep{doh2025llm2fx}, AudioSR \citep{liu2024audiosr} and the released SonicMaster checkpoint, covering parametric mastering, text-driven parameter estimation and generative restoration. The DSP preset and AudioSR take no instruction; all baseline settings are in Appendix~\ref{app:impl}.

\subsection{Implementation details and metrics}

\label{sec:impl}
Architecture, schedule and inference settings are in Appendix~\ref{app:impl}, metric settings in
Appendix~\ref{app:metrics}. Paired metrics compare each output with its reference decoded from the
same latent, so autoencoder error is excluded and an unchanged pass-through input scores mel-SSIM
$1$. We report three signal measures, mel-SSIM, log-spectral distance (LSD) and mel-spectral KL,
and a paired KL between PANNs Cnn14 AudioSet posteriors~\citep{kong2020panns}. Distributional
measures catch shifts shared across outputs, such as a common compression signature, that paired
measures average out: Fr\'echet distance~\citep{kilgour2019frechet} over PANNs (FD) and CLAPcembeddings~\citep{wu2023laionclap} (CLAP-FAD), since FAD depends on the
embedding~\citep{gui2024adaptingfad,tailleur2024fadembedding}. Fr\'echet estimates are biased at
these sample sizes, so we read only rankings. \wild has no reference, so we report Audiobox
PQ~\citep{tjandra2025audioboxaesthetics} and the fraction of tracks improved, with BS.1770
loudness, true peak and PLR~\citep{itu2023bs1770} in Section~\ref{sec:mpo-changes}.

\subsection{Main Results}
\label{sec:main-results}
\paragraph{Mastering quality and correction.}
Table~\ref{tab:main} gives both settings. On \wild, \prism adds $+0.509$ production quality and
improves $79.3\%$ of tracks, against $+0.086$ for the released SonicMaster checkpoint. Part of that
gap is continued training: the same architecture trained further on the SonicMaster corpus alone
gains $+0.323$ (Section~\ref{sec:corpus-ablation}), leaving $+0.120$ to the new corpus and $+0.066$
to MPO. AudioSR gains a similar $+0.084$ by extending high frequencies. The text-driven baselines
do worse than doing nothing: Text2FX loses $0.389$ PQ and drops pass-through fidelity to $0.492$,
because fitting an effects chain to a text embedding alters already-mastered and degraded audio
alike, and LLM2Fx leaves mastered input untouched but its predicted EQ and reverb degrade every
paired measure on degraded input. On synthetic chains the gap widens: \prism improves mel-SSIM by
$+0.112$ against SonicMaster's $+0.002$, and preserves already-mastered input at $0.978$ against
$0.821$. Appendix~\ref{sec:scenarios} breaks this down by scenario.

\paragraph{Fidelity.}\label{sec:distribution} Table~\ref{tab:distributional} separates the systems
more sharply than mel-SSIM does. \prism is the only system that improves on the degraded input under all five measures, roughly halving LSD and cutting PANNs FD from $11.234$ to $2.519$. No baseline improves all three paired measures, and the best baseline FD ($9.177$, AudioSR) and CLAP-FAD ($0.129$, SonicMaster) rank well behind \prism. Appendix~\ref{app:distribution} covers where the measures disagree.

\begin{table}[t]
\centering
\footnotesize
\setlength{\tabcolsep}{4pt}
\renewcommand{\arraystretch}{1.1}
\resizebox{0.9\linewidth}{!}{%
\begin{tabular}{@{}lcccccc@{}}
\toprule
& \multicolumn{2}{c}{\textsc{Wild}} & \multicolumn{2}{c}{\textsc{Compound} val} & \multicolumn{2}{c}{\textsc{Compound} test} \\
\cmidrule(lr){2-3}\cmidrule(lr){4-5}\cmidrule(lr){6-7}
system & PQ & improved & mel-SSIM & pass-through & mel-SSIM & pass-through \\
\midrule
Unprocessed input         & $5.364$ & -- & $0.5955$ & $1.0000$ & $0.5833$ & $1.0000$ \\
\addlinespace
DSP preset                & $5.369_{+0.005}$ & 46.7\% & $0.5937_{-0.0017}$ & $0.9890$ & $0.5801_{-0.0031}$ & $0.9865$ \\
Text2FX~\citep{chu2025text2fx}                   & $4.975_{-0.389}$ & 29.4\% & $0.3919_{-0.2036}$ & $0.4923$ & $0.4007_{-0.1826}$ & $0.5035$ \\
LLM2Fx~\citep{doh2025llm2fx}                    & $5.297_{-0.067}$ & 32.1\% & $0.5888_{-0.0067}$ & $1.0000$ & $0.5753_{-0.0080}$ & $1.0000$ \\
AudioSR~\citep{liu2024audiosr}                   & $5.448_{+0.084}$ & 64.1\% & $0.6142_{+0.0187}$ & $0.9593$ & $0.5909_{+0.0077}$ & $0.9478$ \\
SonicMaster~\citep{melechovsky2025sonicmaster}               & $5.450_{+0.086}$ & 52.8\% & $0.6005_{+0.0051}$ & $0.8214$ & $0.5854_{+0.0021}$ & $0.8172$ \\
\addlinespace
\midrule
PRISM w/o comp.\ corpus   & $5.687_{+0.323}$ & 68.1\% & $0.5967_{+0.0013}$ & $0.8015$ & $0.5831_{-0.0002}$ & $0.8034$ \\
PRISM w/o MPO             & $5.807_{+0.443}$ & 76.7\% & $0.7177_{+0.1222}$ & $0.9843$ & $0.6935_{+0.1102}$ & $0.9835$ \\
\textbf{PRISM}             & $\mathbf{5.873}_{+0.509}$ & \textbf{79.3\%} & $\mathbf{0.7183}_{+0.1229}$ & $0.9779$ & $\mathbf{0.6949}_{+0.1116}$ & $0.9770$ \\
\bottomrule
\end{tabular}}
\caption{Main results. Subscripts: change from the unprocessed input. \textsc{Wild}: Audiobox PQ on real releases, \emph{improved}: fraction of tracks whose PQ rises. Pass-through: mel-SSIM on
already-mastered input. Bold marks the best system, pass-through columns excluded; set sizes in Table~\ref{tab:evalsets}.}
\label{tab:main}
\end{table}
\begin{table}[t]
\centering\footnotesize
\setlength{\tabcolsep}{3.5pt}
\resizebox{0.85\textwidth}{!}{%
\begin{tabular}{@{}lccccc@{}}
\toprule
 & \multicolumn{3}{c}{paired} & \multicolumn{2}{c}{distributional} \\
\cmidrule(lr){2-4}\cmidrule(lr){5-6}
system & LSD $\downarrow$ & mel-KL $\downarrow$ & PANNs KL $\downarrow$
       & FD $\downarrow$ & CLAP-FAD $\downarrow$ \\
\midrule
Degraded input & $24.171$ & $0.5219$ & $0.3903$ & $11.234$ & ${\approx}0.157$ \\
\midrule
DSP preset          & $23.542_{-0.629}$  & $0.5394_{+0.0176}$ & $0.3911_{+0.0008}$ & $11.240_{+0.006}$  & $0.1577$ \\
Text2FX~\citep{chu2025text2fx}             & $25.301_{+1.130}$  & $1.3107_{+0.7888}$ & $0.9911_{+0.6008}$ & $31.026_{+19.792}$ & $0.4196$ \\
LLM2Fx~\citep{doh2025llm2fx}              & $24.250_{+0.079}$  & $0.6149_{+0.0930}$ & $0.4114_{+0.0211}$ & $12.179_{+0.945}$  & $0.1688$ \\
AudioSR~\citep{liu2024audiosr}             & $18.774_{-5.397}$  & $0.5257_{+0.0039}$ & $0.3712_{-0.0191}$ & $9.177_{-2.057}$   & $0.1748$ \\
SonicMaster~\citep{melechovsky2025sonicmaster}         & $25.000_{+0.829}$  & $0.4794_{-0.0425}$ & $0.3525_{-0.0378}$ & $9.428_{-1.806}$   & $0.1290$ \\
\midrule
\textsc{Prism} w/o comp.\ corpus & $25.977_{+1.806}$ & $0.4754_{-0.0465}$ & $0.3585_{-0.0318}$ & $9.570_{-1.664}$ & $0.1352$ \\
\textsc{Prism} w/o MPO           & $13.390_{-10.781}$ & $0.1423_{-0.3796}$ & $0.1620_{-0.2283}$ & $2.586_{-8.648}$ & $0.0326$ \\
\textsc{Prism}                   & $\mathbf{13.213}_{-10.958}$ & $\mathbf{0.1383}_{-0.3836}$ & $\mathbf{0.1597}_{-0.2306}$ & $\mathbf{2.519}_{-8.715}$ & $0.0304$ \\
\bottomrule
\end{tabular}}
\caption{Fidelity on \textsc{Compound} test. Subscripts: change from the degraded input. Column groups follow Section~\ref{sec:impl}; FD uses PANNs Cnn14 and CLAP-FAD uses CLAP audio embeddings. CLAP-FAD scores a random 10\,s window per clip, so it varies across runs, carries no subscript.}
\label{tab:distributional}
\end{table}
\begin{figure}[t]
\centering
\begin{minipage}[b]{0.50\textwidth}
  \centering
  \includegraphics[width=0.9\linewidth,height=4.9cm,keepaspectratio]{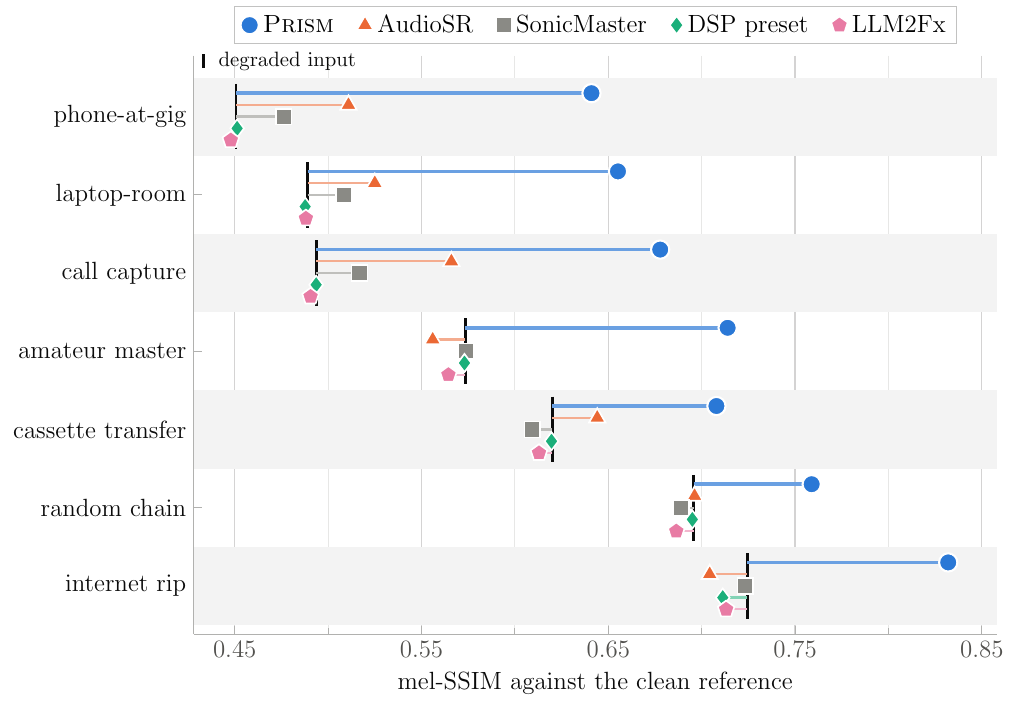}
\subcaption{Mel-SSIM by synthetic scenario; black ticks mark degraded inputs.}
  \label{fig:scenarios}
\end{minipage}\hfill
\begin{minipage}[b]{0.465\textwidth}
  \centering
  \includegraphics[width=0.9\linewidth,height=4.9cm,keepaspectratio]{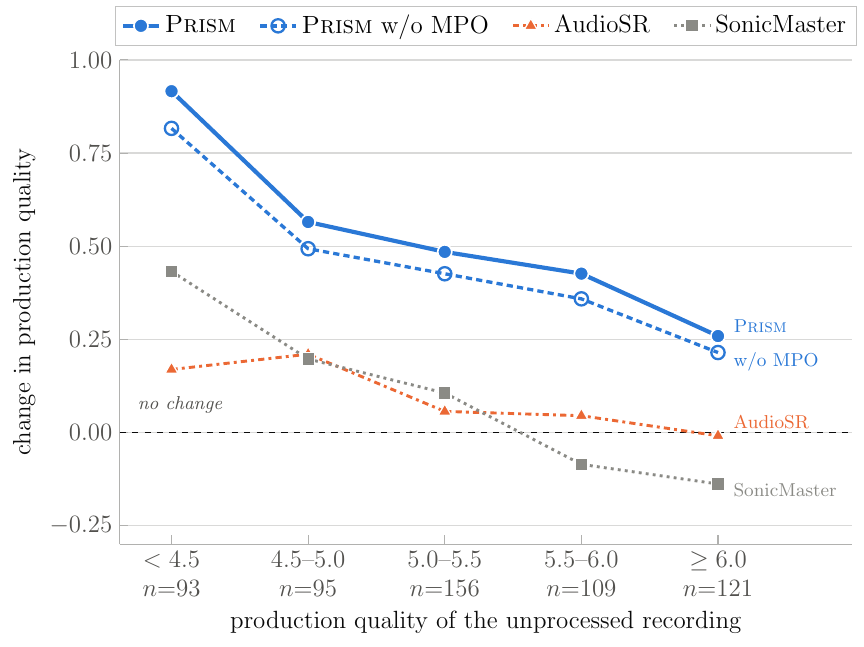}
\subcaption{Mean production-quality gain by input-quality bin ($n=93,95,156,109,121$).}
  \label{fig:wild-severity}
\end{minipage}
\caption{Gain by input quality. (\subref{fig:scenarios})~\textsc{Compound} validation, scenarios and random chains. (\subref{fig:wild-severity})~\textsc{Wild}, binned by the Audiobox PQ of the evaluated excerpt.}
\label{fig:severity}
\end{figure}
\paragraph{Contribution of the corpus:}\label{sec:corpus-ablation} Table~\ref{tab:corpus} (Appendix~\ref{app:composition}) varies only the training data. Training on the \textsc{SonicMaster} corpus alone gains just $+0.001$ mel-SSIM on \textsc{Compound} validation, despite 11,000 steps against 4,500 for the \textsc{Compound} model, so shallow, independently sampled combinations do not transfer to our chains; adding our corpus raises the mel-SSIM gain from $+0.001$ to $+0.122$ and \wild PQ by a further $+0.120$.. The \textsc{SonicMaster}-only model raises \wild PQ but does not improve correction on our chains. Pass-through fidelity rises from $0.802$ to $0.984$ with our corpus, which, unlike the \textsc{SonicMaster} corpus, contains pass-through pairs; we do not isolate these pairs from the rest of the corpus. Drawing severity once per degradation type rather than once per chain changes results negligibly ($-0.0025$ mel-SSIM, $-0.0018$ pass-through, $+0.015$ PQ).

\emph{The advantage does not grow with depth.} Scenario chains are both deeper and more severe than random ones, so we compare the \textsc{SonicMaster}-only and union models of Table~\ref{tab:corpus} on the $738$ random-chain examples of \compound validation and test, where depth is drawn independently. The advantage stays between $+0.072$ and $+0.078$ mel-SSIM at every depth from one to five, and between $+0.068$ and $+0.081$ at depths one to four when restricted to degradation types with a SonicMaster counterpart (depth five has only six such examples). Gains rise with depth for both models only because deeper chains degrade more: with input mel-SSIM held fixed, the gain per added degradation is slightly negative ($-0.0053$, 95\% CI $[-0.0081, -0.0024]$, union; $-0.0052$ $[-0.0092, -0.0014]$, \textsc{SonicMaster}-only). The corpus therefore helps at every depth, single degradations included\rev{, and regardless of chain order or the new degradation types (Appendix~\ref{app:corpus-sources})}.

\begin{table}[t]
\centering
\footnotesize
\setlength{\tabcolsep}{6pt}
\resizebox{0.8\textwidth}{!}{%
\begin{tabular}{@{}llcccc@{}}
\toprule
& & \multicolumn{3}{c}{degraded input} & mastered input \\
\cmidrule(lr){3-5}\cmidrule(lr){6-6}
model & corpus & gain & sensitivity & share of gain & sensitivity \\
\midrule
Text2FX              & \textsc{Compound}    & $-0.2036$ & $+0.0009$ & --       & $-0.0550$ \\
LLM2Fx               & \textsc{Compound}    & $-0.0067$ & $+0.0020$ & --       & $+0.0341$ \\
SonicMaster          & \textsc{Compound}    & $+0.0051$ & $+0.0010$ & --       & $-0.0275$ \\
\textsc{SonicMaster}-only & \textsc{Compound} & $+0.0013$ & $+0.0022$ & --       & $-0.0350$ \\
PRISM w/o MPO        & \textsc{Compound}    & $+0.1222$ & $+0.0024$ & $2.0\%$  & $+0.0264$ \\
PRISM                & \textsc{Compound}    & $+0.1229$ & $+0.0021$ & $1.7\%$  & $+0.0324$ \\
\addlinespace
SonicMaster          & \textsc{SonicMaster} & $+0.1212$ & $+0.0699$ & $57.7\%$ & -- \\
PRISM                & \textsc{SonicMaster} & $+0.1251$ & $+0.0488$ & $39.0\%$ & -- \\
\bottomrule
\end{tabular}}
\caption{Instruction use. \emph{Gain}: mel-SSIM improvement over the degraded input. \emph{Sensitivity}: gain lost when the instruction is swapped for another example's; on already-mastered input, the change under a mismatched instruction. \emph{Share}: sensitivity as a fraction of gain, omitted where the gain is negative or negligible. \textsc{SonicMaster}-only is \textsc{Prism} w/o comp.\ corpus in Table~\ref{tab:main}.}
\label{tab:instruction}
\end{table}
\paragraph{Quality--preservation trade-off:}\label{sec:frontier} MPO raises \wild production quality from $5.807$ to $5.873$ and the share of improved tracks from $76.7\%$ to $79.3\%$, while correction is unchanged or slightly better ($+0.0006$ mel-SSIM on \compound validation, $+0.0014$ on test). The cost is preservation: pass-through fidelity falls from $0.984$ to $0.978$ (Table~\ref{tab:main}). Across the $25$ checkpoints of the run, validation mel-SSIM stays within $0.0012$ while pass-through fidelity declines steadily, so the checkpoints trace a trade-off between quality and preservation rather than trading correction for quality (Appendix~\ref{app:frontier}).
\begin{table}[t]
\centering\small
\caption{\wild{} at matched loudness (574 tracks): paired PQ differences with 95\% bootstrap
intervals, and the share of tracks on which the first system scores higher. MPO rows are relative to
\prism{} w/o MPO. \emph{mel-SSIM agrees}: the 2{,}778 pairs where mel-SSIM alone selects the same
preferred and rejected outputs as the full ranking. \emph{mel-SSIM only}: all 10{,}000 pairs
re-ranked by mel-SSIM.}
\label{tab:wild-matched}
\begin{tabular}{lcc}
\toprule
comparison & PQ difference & tracks improved \\
\midrule
\prism{} $-$ SonicMaster & $+0.345$ [0.307, 0.385] & 80\% \\
\prism{} w/o MPO $-$ SonicMaster & $+0.289$ [0.252, 0.326] & 76\% \\
\midrule
MPO, original ranking & $+0.056$ [0.051, 0.062] & 87\% \\
MPO, mel-SSIM agrees (2{,}778 pairs) & $+0.044$ [0.040, 0.049] & 88\% \\
MPO, mel-SSIM only (10{,}000 pairs) & $+0.025$ [0.021, 0.029] & 71\% \\
\bottomrule
\end{tabular}
\end{table}
\paragraph{What preference optimisation changes.}\label{sec:mpo-changes}
MPO ranks candidates with the predictor we also report, so its gain could belong to the predictor rather than the listener. Measures outside the ranking argue against that.  \rev{On \compound{} test, MPO improves three paired measures it never ranks (LSD, mel-spectral KL and PANNs KL; all significant, Appendix~\ref{app:frontier}), and PANNs FD falls from 2.586 to 2.519. Its \wild{} gain also holds without Audiobox in the ranking: with preferences set by mel-SSIM alone, MPO keeps 78\% of the gain on the 2{,}778 pairs where mel-SSIM agrees with the full ranking, and still raises PQ with all 10{,}000 pairs re-ranked (Table~\ref{tab:wild-matched}; Appendix~\ref{app:mpo-fidelity}).} The gain tracks input quality, falling from $+0.100$ on the lowest-quality \wild inputs to $+0.044$ on the highest, and from $+0.061$ on degraded \compound validation input to $+0.013$ on already-mastered input (Table~\ref{tab:dose}). That is consistent with correction, though poor inputs leave more headroom for any predictor-driven change. The cost is preservation (0.984 $\to$ 0.978). \rev{In a second listening test, listeners chose \prism{} and \prism{} w/o MPO equally often (Section~\ref{sec:listening}).}

\emph{Quality gains beyond loudness.} Matching every output to its input's integrated loudness (BS.1770) before scoring leaves \prism $+0.483$ [$+0.432$, $+0.534$] of its $+0.509$ gain, with $80.7\%$ of tracks still improving. \rev{At matched loudness \prism{} leads SonicMaster by $+0.345$ PQ, and $+0.289$ of that lead is already there before MPO (Table~\ref{tab:wild-matched}).} \prism raises loudness by only $1.0$\,LU and lifts the peak-to-loudness ratio from $10.5$ to $11.2$\,dB, the opposite of the heavier limiting a loudness exploit needs, and per track its gain is anticorrelated with its loudness change ($\rho = -0.27$, $n = 574$). SonicMaster instead adds $5.0$\,LU and drops the ratio to $8.4$\,dB. Brightness and bandwidth do not explain it either (Appendix~\ref{app:distribution}).

\subsection{Does the model know what is wrong?}
\label{sec:probe}
A model that repairs a master must find what is wrong with it, yet no term in its loss asks for this. We test whether that knowledge is in the hidden states, and whether it depends on the
training corpus.

\paragraph{Protocol.} We freeze each model and give it an empty instruction. On each of the 24 blocks (double-stream D0--D5, single-stream S0--S17) we time-average the audio-token states and fit a linear probe \citep{alain2016understanding}, a multi-label logistic regression over \sonicmaster's five degradation groups (EQ, dynamics, reverb, amplitude, stereo). Using its groups rather than our 24 types puts both models on the same labels: 19 of our types map to a group, and the 5 fall outside all five and are labelled negative. Each probe trains on 10k clips from its model's corpus and is tested on that corpus and on the other. Base rates $\pi$ differ between the two test sets, so we report chance-corrected AP, $\mathrm{cAP}=(\mathrm{AP}-\pi)/(1-\pi)$ (Appendix~\ref{app:probe}).

\begin{figure}[t]
\centering
\includegraphics[width=0.8\linewidth]{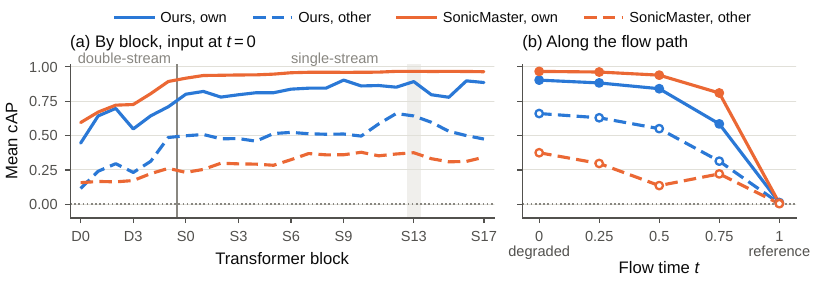} %
\caption{Mean cAP over the five groups (0 = chance); solid: own corpus, dashed: other corpus. (a)~By block at $t{=}0$; grey band: S13 (Table~\ref{tab:probe}). (b)~Along the flow path, each pair at its best block at $t{=}0$ (own/other: S9/S12 for ours, S15/S13 for \sonicmaster); at $t{=}1$ the input is the clean.}
\label{fig:probe}
\end{figure}

\paragraph{Both models encode the damage, but only one code transfers.} With no instruction, a
single hidden layer says which groups are present: on its own corpus our model reaches mean AP
$0.925$ and \sonicmaster $0.982$ (Table~\ref{tab:probe}). The asymmetry is in transfer. Our probes
still read the \sonicmaster test set, all five groups well above chance (cAP $0.64$), whereas
\sonicmaster's probes reach cAP $0.38$ on our chains, with stereo at chance. What transfers is also
built deeper: after the first block each probe reads its own corpus (cAP $0.45$ and $0.59$) but
barely the other ($0.12$ and $0.16$), and cross-corpus readability peaks at S12 or S13
(Figure~\ref{fig:probe}a). The training corpus thus shapes which faults can be read from the hidden
states, not only which faults get fixed.

\paragraph{Control and scope.} Probing along the flow path, where the input is $(1-t)\,z_{\mathrm{deg}}+t\,z^\star$ as in Eq.~\ref{eq:flow}, every probe falls to within $0.04$ AP of its base rate at the reference end (Figure~\ref{fig:probe}b). The music is fully present there, so what the probes read at the degraded end comes almost entirely from the degradation. Two limits apply: a probe shows that information is present, not that the model uses it, and each comparison changes the weights and the probe's training data together, both of which follow from the training corpus, the variable we study (Appendix~\ref{app:probe-limits}). 
\begin{table}[t]
\centering
\small
\setlength{\tabcolsep}{5pt}
\caption{Probing block S13 at $t{=}0$: AP per group, grey rows are base rates, cAP is chance-corrected AP averaged over groups. S13 is \sonicmaster's best block on chains; every other row is within 0.010 mean AP of its own best block (Appendix~\ref{app:probe-results}).}
\label{tab:probe}
\resizebox{0.65\textwidth}{!}{%
\begin{tabular}{@{}lccccccc@{}}
\toprule
Model (test corpus) & EQ & Dyn. & Rev. & Amp. & Stereo & mAP & cAP \\
\midrule
\multicolumn{8}{@{}l}{Chain test set (1{,}550 clips)} \\
\quad \textcolor{gray}{chance (base rate)} & \textcolor{gray}{.770} & \textcolor{gray}{.588} & \textcolor{gray}{.137} & \textcolor{gray}{.259} & \textcolor{gray}{.113} & \textcolor{gray}{.373} & \textcolor{gray}{0} \\
\quad Ours (own corpus) & .987 & .971 & .978 & .843 & .848 & .925 & .89 \\
\quad \sonicmaster{} (other corpus) & .908 & .644 & .764 & .551 & .130 & .599 & .38 \\
\midrule
\multicolumn{8}{@{}l}{\sonicmaster{} test set (7{,}000 clips)} \\
\quad \textcolor{gray}{chance (base rate)} & \textcolor{gray}{.584} & \textcolor{gray}{.235} & \textcolor{gray}{.382} & \textcolor{gray}{.286} & \textcolor{gray}{.149} & \textcolor{gray}{.327} & \textcolor{gray}{0} \\
\quad \sonicmaster{} (own corpus) & .961 & .963 & .997 & .995 & .993 & .982 & .97 \\
\quad Ours (other corpus) & .814 & .579 & .956 & .594 & .874 & .764 & .64 \\
\bottomrule
\end{tabular}}
\end{table}
 
\subsection{What the instruction controls}
\label{sec:instruction}

\paragraph{Whether to intervene.} On already-mastered input nothing in the signal says whether to
act, so the decision must come from the instruction. Under the correct instruction \prism leaves such input nearly unchanged; a mismatched one more than doubles the departure ($1 - \text{mel-SSIM}$ from $0.022$ to $0.055$), a gap of $+0.032$ that MPO widens from $+0.026$ (Table~\ref{tab:instruction}). SonicMaster ($-0.028$), Text2FX ($-0.055$) and the \textsc{SonicMaster}-only model trained without pass-through pairs ($-0.035$) all alter already-mastered audio \emph{less} under the wrong instruction, so none reads it as a cue to hold back; LLM2Fx's positive gap arises only because it processes nothing under the correct one. Even mismatched, \prism retains a pass-through mel-SSIM of $0.946$, above SonicMaster's $0.849$ mismatched and $0.821$ correct.

\paragraph{Which degradation to correct.} On degraded input, the weight of the instruction appears to depend on the corpus. In the  corpus where every degradation is named, swapping in another example's instruction removes $39.0\%$ of \prism's gain and $57.7\%$ of SonicMaster's (a text-blind model would lose nothing); on our chains it removes only $1.7\%$, and even Text2FX, whose only mechanism is text, changes by just $+0.0009$. Either the audio itself reveals what to correct when several degradations co-occur, or our instructions, which name only one or two of them, carry less information by construction. The instruction thus governs whether the model acts but not where: naming one of several co-occurring degradations does not make the model correct it preferentially (Appendix~\ref{app:compliance}).

\subsection{Listening study}
\label{sec:listening}

Every result so far comes from a learned predictor or a signal measure, and MPO ranks its own candidates with one of the predictors we then report. Ten listeners with mixing or mastering
experience each judged the same 15 trials. A trial plays one input processed by \prism, SonicMaster and AudioSR as three players marked A, B and C in an order drawn per trial, and asks
which version has the best production and mastering quality. There is no reference and no ``no preference'' option, so chance is $33.3\%$. Ten inputs come from \compound test and five from
\wild, giving 150 judgements over headphones. Protocol, per-item votes and statistics are in Appendix~\ref{app:listening}.

\begin{table}[t]
\centering
\footnotesize
\setlength{\tabcolsep}{6pt}
\resizebox{0.7\columnwidth}{!}{%
\begin{tabular}{@{}lrcccc@{}}
\toprule
& & \multicolumn{3}{c}{chosen as best (\% of judgements)} & \\
\cmidrule(lr){3-5}
subset & judgements & AudioSR & SonicMaster & \textsc{Prism} & \textsc{Prism} modal \\
\midrule
\compound test & $10\times10=100$ & $7.0$ \scriptsize{$[0,18]$}  & $8.0$ \scriptsize{$[0,21]$}  & $\mathbf{85.0}$ \scriptsize{$[68,97]$} & $10/10$ \\
\wild          & $5\times10=50$   & $16.0$ \scriptsize{$[0,40]$} & $42.0$ \scriptsize{$[18,70]$} & $42.0$ \scriptsize{$[16,68]$}          & $2/5$ \\
\midrule
all items      & $15\times10=150$ & $10.0$ \scriptsize{$[1,23]$} & $19.3$ \scriptsize{$[7,35]$}  & $\mathbf{70.7}$ \scriptsize{$[53,87]$} & $12/15$ \\
\bottomrule
\end{tabular}}
\caption{Ten listeners with mixing or mastering experience each judged the same 15 trials and picked the version with the best production and mastering quality, so chance is $33.3\%$. Brackets are 95\% percentile intervals from a bootstrap that resamples listeners and items together. \emph{\textsc{Prism} modal}: items on which \textsc{Prism} received more votes than either other system. Bold marks a rate whose interval excludes chance. Per-item counts are in Table~\ref{tab:listening-items}.}
\label{tab:listening}
\end{table}

Listeners chose \prism in $70.7\%$ of judgements and all ten chose it above chance (sign test,
$p = 0.001$); the intervals in Table~\ref{tab:listening} come from a bootstrap resampling listeners
and items, since judgements are nested in both. On the ten synthetic chains the margin is large,
$85.0\%$ $[68, 97]$ against $8.0\%$, with \prism modal on every item. On the five \wild items
\prism and SonicMaster tie at $42.0\%$ and the interval contains chance; five items cannot rank
three systems, so the predicted \wild gain of $+0.509$ against $+0.086$ is not corroborated by
listeners and we report it as a predictor score rather than a perceptual claim. Stimuli were not loudness-matched, which normally favours the louder system. \rev{On \wild{}, SonicMaster adds 5.0\,LU against \prism's 1.0\,LU (Section~\ref{sec:main-results}), and the two items it won were ones where its output was 1.7 and 2.5\,LU louder than \prism's (Appendix~\ref{app:five-items}).} The unprocessed input is absent, so the study ranks the systems against each other rather than against leaving a track alone.

\begin{table}[t]
\centering\small
\small
\begin{tabular}{lrccc}
\toprule
 & & \multicolumn{2}{c}{chosen as best (\% of judgements)} & \\
\cmidrule(lr){3-4}
subset & judgements & \textsc{Prism} w/o MPO & \textsc{Prism} & \textsc{Prism} modal \\
\midrule
\textsc{Compound} test & $10\times9=90$ & 50.0 {\scriptsize[31, 69]} & 50.0 {\scriptsize[31, 69]} & 5/10 \\
\textsc{Wild}          & $5\times9=45$  & 46.7 {\scriptsize[22, 71]} & 53.3 {\scriptsize[29, 78]} & 3/5 \\
\midrule
all items              & $15\times9=135$ & 48.9 {\scriptsize[35, 63]} & 51.1 {\scriptsize[37, 65]} & 8/15 \\
\bottomrule
\end{tabular}
\caption{Nine listeners each chose the better of \textsc{Prism} and \textsc{Prism} without MPO in
the same 15 trials (chance 50\%). All clips were normalised to $-23$\,LUFS, and trial and option
order were shuffled per listener. Brackets: 95\% bootstrap intervals over listeners and items.
\textsc{Prism} \emph{modal}: items where \textsc{Prism} received more votes. No interval excludes
chance.}
\label{tab:mpo_listening}
\end{table}
\rev{\textbf{Is MPO audible?} We ran a second blind test on the same 15 items as Table~\ref{tab:listening} (ten from \compound{} test, five from \wild). In each trial, listeners heard \prism{} and \prism{} w/o MPO and chose the better one. All clips were normalised to $-23$\,LUFS, and trial and option order were shuffled per listener. Nine listeners gave 135 judgements (Table~\ref{tab:mpo_listening}). They chose \prism{} in 51.1\% of them (50.0\% on \compound, 53.3\% on \wild). Listeners chose the two equally often, so MPO's gains in predicted quality and fidelity come at no audible cost.}
\section{Conclusion}
\label{sec:conclusion}
A mastering model can only correct the damage its training data contains, and prior corpora
contain at most three independent effects. Training on ordered chains of up to eight, with
pass-through pairs and one offline round of preference refinement, closes a gap that further
training on the old corpus does not: the prior corpus transfers almost nothing to our chains at
any depth, and only the chain-trained model's hidden states encode faults that a probe can read
across corpora. Listeners confirm the correction result on held-out chains. On real releases the
improvement is so far supported only by a learned predictor, and the five real items in our
listening test cannot separate the systems. Degradation-chain synthesis and preference refinement
should carry over to mixing and to speech enhancement.

\section*{Reproducibility Statement}
The problem, degradation synthesis, model and preference optimisation are specified in Section~\ref{sec:method}. All 24 degradation types, with parameter ranges and severity modes, are listed in Table~\ref{tab:families}, the six production scenarios with their order of application in Table~\ref{tab:scenarios}, and the severity mapping in Appendix~\ref{app:severity}. Corpus construction, quality control and \textsc{Wild} selection are in Appendix~\ref{app:corpus}; architecture, training schedules and the DSP baseline in Appendix~\ref{app:impl}; metric settings in Appendix~\ref{app:metrics}; and the MPO pair construction, including the sampling seed and raw winner--loser gaps, in Appendix~\ref{app:mpo}. The instruction bank is generated once, offline, and is fixed, so the corpus is reproducible without network access. All data and models are public: JamendoMaxCaps \citep{roy2025jamendomaxcaps}, the released SonicMaster corpus and checkpoint \citep{melechovsky2025sonicmaster}, the Stable Audio Open autoencoder \citep{evans2024stableaudioopen}, FLAN-T5 \citep{chung2024flant5} and Audiobox Aesthetics \citep{tjandra2025audioboxaesthetics}. Code, the taxonomy configuration, the instruction bank, checkpoints and per-track outputs will be released upon publication.

\section*{Ethics Statement}
This work uses publicly released, Creative Commons-licensed music from MTG-Jamendo and the released SonicMaster corpus, and involves no personal data. \textsc{Prism} alters recorded music and makes no creative choices; because \textsc{Wild} includes genres in which rough production can be intentional (Appendix~\ref{app:wild-genre}), a higher predicted production quality is not necessarily an improvement from the artist's perspective, and the model should not be applied to an artist's work without their consent. Production-quality scores come from a learned predictor and should not be read as listener judgements.

\section*{LLM Usage Statement}
A large language model (Claude) generated the fixed instruction bank once, offline (Section~\ref{sec:synthesis}). The authors also used an AI assistant to help paraphrase sentences and carry out grammatical checks. All research ideas, experiments and conclusions are the authors', who take full responsibility for the content.

\bibliography{iclr2027_conference}
\bibliographystyle{iclr2027_conference}

\appendix
\newpage
\section{Limitations}
\label{sec:limitations}
First, real-audio evaluation employs a learned quality predictor, which also guides the selection of reference masters (PQ $\ge 7.5$) and the ranking of candidates for MPO. As a result, \textsc{Wild} PQ is not entirely independent of training. \rev{The MPO gain does not require the predictor to choose the preferences, however: with preferences set by mel-SSIM alone, MPO still raises \wild{} PQ (Table~\ref{tab:wild-matched}).}The listening study (Section~\ref{sec:listening}) provides complementary human judgments, and it supports the result on synthetic chains, but its five \wild{} items are too few to separate the systems on real audio. \rev{In a second, loudness-matched test, listeners chose \prism{} and \prism{} w/o MPO equally often.} The real-audio gain \rev{over SonicMaster} therefore rests on the predictor alone, and a larger loudness-matched study that also includes the unprocessed input is the obvious next step. Second, our focus is on the corrective and finishing aspects of mastering. Nine of the 24 types are re-recording and transfer artifacts that an engineer would typically address during pre-processing. Creative choices, such as genre-specific loudness or the use of a reference track, are beyond our scope; therefore, we do not compare against reference-based mastering approaches such as Matchering and ITO-Master~\citep{koo2025itomaster}. \textsc{Wild} also emphasizes experimental, ambient, and noise genres, where rough sound may be intentional. Third, \rev{our analysis of chain depth, order, and degradation types (Appendix~\ref{app:corpus-sources}) compares fixed test subsets. We leave to future work retraining ablations of} chain ordering and pass-through pairs, as well as testing whether the severity formulation of an instruction influences the strength of the model's intervention \rev{, and selective control over individual faults within a chain}.

\section{Severity mapping}
\label{app:severity}

Each parameter $p$ has a range $[a, b]$, a linear or logarithmic scale, and a response to severity:
\begin{equation}
  p =
  \begin{cases}
    a + \tilde{s}\,(b-a) & \text{\emph{direct}: the degradation increases with severity},\\
    b - \tilde{s}\,(b-a) & \text{\emph{inverse}: the parameter value decreases as severity rises},\\
    a + \xi\,(b-a),\quad \xi \sim \mathcal{U}(0,1) & \text{\emph{none}: independent of severity},
  \end{cases}
\end{equation}
where $\tilde{s} = \mathrm{clip}_{[0,1]}(s + \eta)$ and the per-parameter jitter $\eta \sim \mathcal{U}(-\delta, \delta)$, with $\delta = 0.15$, keeps degradations loosely coupled rather than moving in lockstep. Examples of inverse parameters are the SNR of background noise ($35 \to 5$\,dB) and codec bitrate ($192 \to 32$\,kbps); peaking-EQ gain ($0 \to 12$\,dB) is direct. On logarithmic scales the interpolation is geometric; otherwise a resonance sampled uniformly over $800$--$4000$\,Hz would put most of its mass above $2$\,kHz. The \emph{none} mode covers parameters such as the base frequency of mains hum, where no value is worse than another. Drawing $s$ once per degradation type instead of once per chain leaves each family's $\mathrm{Beta}(2,2)$ marginal unchanged and alters only whether severities move together within a chain.

\section{Degradation taxonomy and production scenarios}
\label{app:taxonomy}

Table~\ref{tab:families} lists the 24 degradation types by stage, with their parameters, severity modes (Appendix~\ref{app:severity}) and SonicMaster counterparts. Mode \emph{d} is direct, \emph{i} inverse and \emph{n} independent of severity; ranges marked log are interpolated geometrically. Table~\ref{tab:scenarios} gives the order in which each production scenario applies its degradations.

\begin{table}[h]
\centering
\scriptsize
\setlength{\tabcolsep}{3pt}
\renewcommand{\arraystretch}{1.05}
\begin{tabular}{@{}llp{0.56\linewidth}c@{}}
\toprule
stage & degradation type & parameters (range, mode) & SM \\
\midrule
Mix \& & peaking-EQ imbalance & 1--4 bands of alternating sign (d); gain 0--12\,dB (d); $Q$ 0.4--6 (n) & \checkmark \\
mastering & over-compression & threshold $-40$ to $-8$\,dB (i); ratio 2--20 (d); attack 0.5--40\,ms (i); release 30--800\,ms (n) & \checkmark \\
 & digital clipping & ceiling 2--9\,dB below the clip's peak (i); oversampling $\{1,4\}$ & \checkmark \\
 & stereo-width error & width 0--1.8, narrowing or over-widening (n) & \checkmark \\
 & low-mid build-up & boost 2--10\,dB at 200--500\,Hz (d) & \checkmark \\
 & loss of air & high shelf at 10\,kHz, cut 3--12\,dB (d) & \checkmark \\
 & dull top end & high shelf at 6\,kHz, cut 3--12\,dB (d) & \checkmark \\
 & excess brightness & high shelf at 6\,kHz, boost 3--12\,dB (d) & \checkmark \\
 & thin low-mids & low shelf at 400\,Hz, cut 3--12\,dB (d) & \checkmark \\
 & upper-range roll-off & 4\,kHz low-pass, order 2--8 (d) & \checkmark \\
 & transient softening & attack 1--20\,ms (i); release 20--200\,ms (d); look-ahead 1--8\,ms (n); reduction 3--18\,dB (d) & \checkmark \\
 & recessed vocal & band-stop 350--3500\,Hz, attenuation 3--20\,dB (d) & \checkmark \\
 & low programme level & amplitude 0.05--0.7, log (i) & \checkmark \\
 & harmonic saturation & drive 2--24\,dB (d); wet mix 0.3--1.0 (d) & -- \\
 & over-limiting & threshold $-18$ to $-1$\,dB (i); attack 5--100\,ms (i); release 5--100\,ms (n) & -- \\
\midrule
Re-recording & transducer coloration & low cut 80--500\,Hz, log (d); high cut 3.5--12\,kHz, log (i); resonance 0.8--4\,kHz, log (n), 0--9\,dB (d); tilt $-6$ to $6$\,dB (n) & \checkmark \\
 & room reverberation & RT60 0.2--1.4\,s (d); distance 0.3--6\,m (d); absorption 0.15--0.75 (i) & \checkmark \\
 & automatic gain control & target $-24$ to $-12$\,LUFS (n); attack 5--120\,ms (i); release 80--1200\,ms (i); max.\ gain 6--24\,dB (d) & -- \\
 & background noise & crowd, hiss, street, room tone or Gaussian (n); SNR 5--35\,dB (i) & -- \\
 & mains hum & 50/60\,Hz (n); harmonics 1--6 (d); level $-48$ to $-28$\,dB (d) & -- \\
\midrule
Transfer \& & lossy-codec artefacts & Opus, AAC or MP3 (n); bitrate 32--192\,kbps, log (i); generations 1--3 (d) & -- \\
distribution & band-limiting & cutoff 4--16\,kHz, log (i); order 4--10 (d) & partial \\
 & dropouts & rate 1--30/min (d); duration 20--400\,ms (d); depth $-60$ to $-6$\,dB (i) & -- \\
 & wow \& flutter & wow 0.3--2\,Hz (n); flutter 6--14\,Hz (n); depth 3--45\,cents (d) & -- \\
\bottomrule
\end{tabular}
\caption{The 24 degradation types. \emph{SM}: counterpart in the SonicMaster bank. SonicMaster models transducer coloration with measured microphone impulse responses where ours is parametric, and its band-limiting is a fixed $4$\,kHz low-pass. Instructions for \emph{excess brightness} keep SonicMaster's correction label ``darkness''.}
\label{tab:families}
\end{table}

\begin{table}[h]
\centering
\scriptsize
\setlength{\tabcolsep}{4pt}
\begin{tabular}{@{}lp{0.72\linewidth}@{}}
\toprule
scenario & degradations, in the order applied \\
\midrule
phone at a gig & background noise $\rightarrow$ transducer $\rightarrow$ AGC $\rightarrow$ codec $\rightarrow$ band-limiting \\
laptop across a room & room $\rightarrow$ transducer $\rightarrow$ AGC $\rightarrow$ codec $\rightarrow$ band-limiting \\
cassette transfer & wow \& flutter $\rightarrow$ background noise $\rightarrow$ band-limiting $\rightarrow$ mains hum \\
internet rip & codec $\rightarrow$ band-limiting $\rightarrow$ over-compression $\rightarrow$ over-limiting $\rightarrow$ digital clipping \\
amateur master & low-mid build-up $\rightarrow$ loss of air $\rightarrow$ dull top end $\rightarrow$ transient softening $\rightarrow$ over-compression $\rightarrow$ over-limiting $\rightarrow$ digital clipping $\rightarrow$ stereo-width error \\
call capture & band-limiting $\rightarrow$ transducer $\rightarrow$ AGC $\rightarrow$ mains hum $\rightarrow$ codec $\rightarrow$ dropouts \\
\bottomrule
\end{tabular}
\caption{Production scenarios. Scenario parameter overrides are clamped to each type's range, so a scenario narrows but never widens it. Cassette transfer, internet rip and call capture depart from the stage order used for random chains.}
\label{tab:scenarios}
\end{table}

\section{Corpus construction details}
\label{app:corpus}

\paragraph{Quality control.} A degraded pair is kept only if the reference excerpt exceeds $-45$\,dBFS RMS, the difference signal $x - y^\star$ is at least $-35$\,dB relative to $y^\star$, and no more than $98\%$ of frames are left untouched. Pass-through pairs bypass these checks, which would otherwise reject all of them. Each kept example records the ordered chain with every parameter value, the severity latent $s$, the scenario name and a frame-level mask of untouched regions, so the corpus can be audited.

\paragraph{Instructions.} Severity bands are mild ($s < 0.34$), moderate ($0.34 \le s < 0.67$) and severe ($s \ge 0.67$). The two registers are drawn independently, which lets paraphrase robustness be tested separately from instruction sensitivity. When no complete scenario chain applies, the instruction names one applied degradation type, or two with probability $0.4$, sampled from all types present rather than the last one. The last type in a random chain belongs to the latest stage present, usually transfer or distribution, so keying on it would over-describe codec artefacts and rarely describe mix flaws. Because the bank is fixed, the corpus is reproducible and building it requires no network access.

\begin{figure}[t]
    \centering
    \includegraphics[width=\columnwidth]{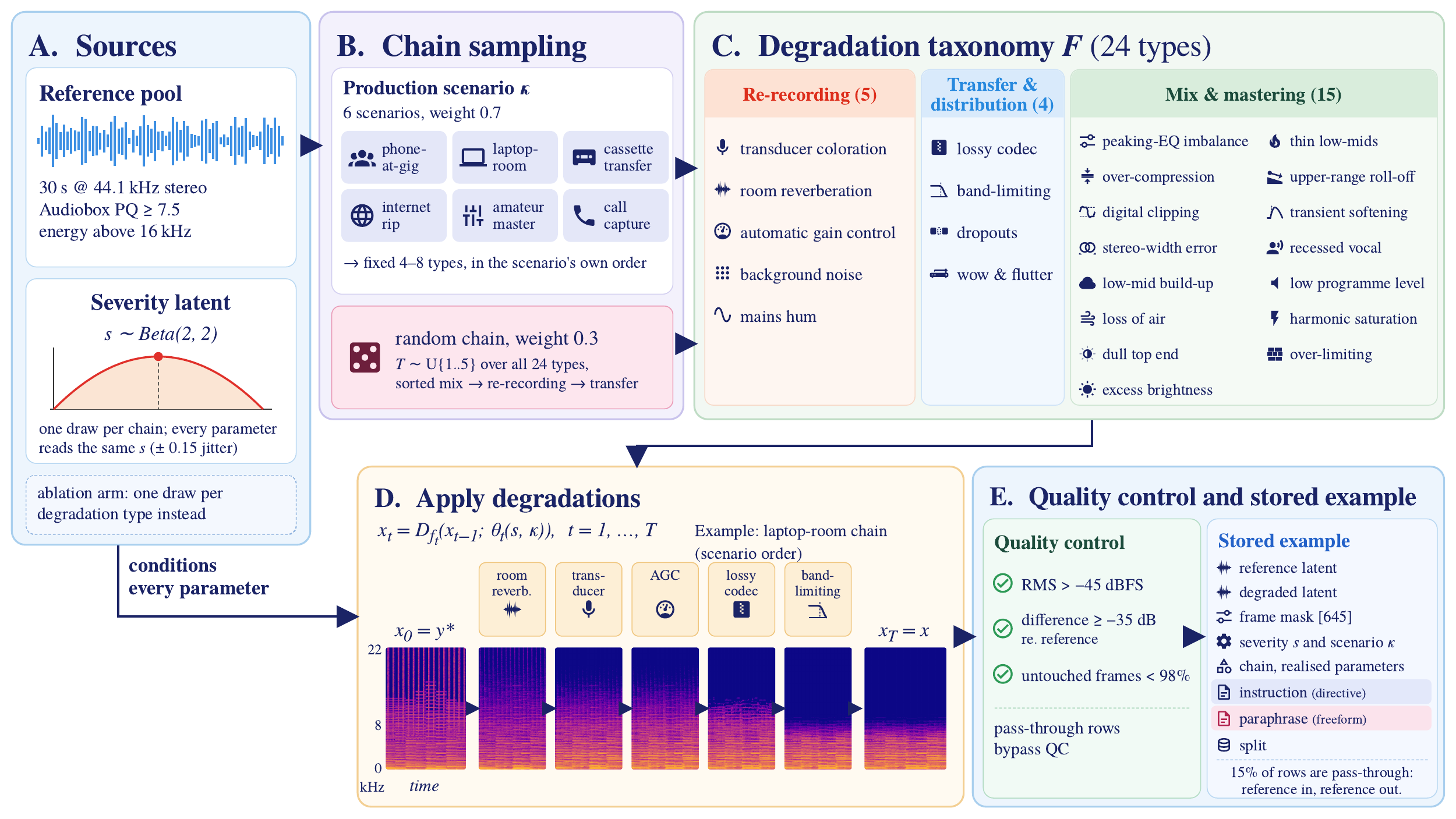}
    \caption{Degradation-chain synthesis. A reference-master excerpt and one severity latent $s \sim \mathrm{Beta}(2,2)$ per chain (A) feed chain sampling (B): a production scenario with probability $0.7$, otherwise a random chain of one to five degradation types ordered mix and mastering~$\rightarrow$~re-recording~$\rightarrow$~transfer and distribution. Types are drawn from the 24-type taxonomy (C; Table~\ref{tab:families}) and applied in order (D); each pair then passes the quality check and is stored with its full chain record (E).}
    \label{fig:synthesis}
\end{figure}
\begin{figure}
    \centering
    \includegraphics[width=\columnwidth]{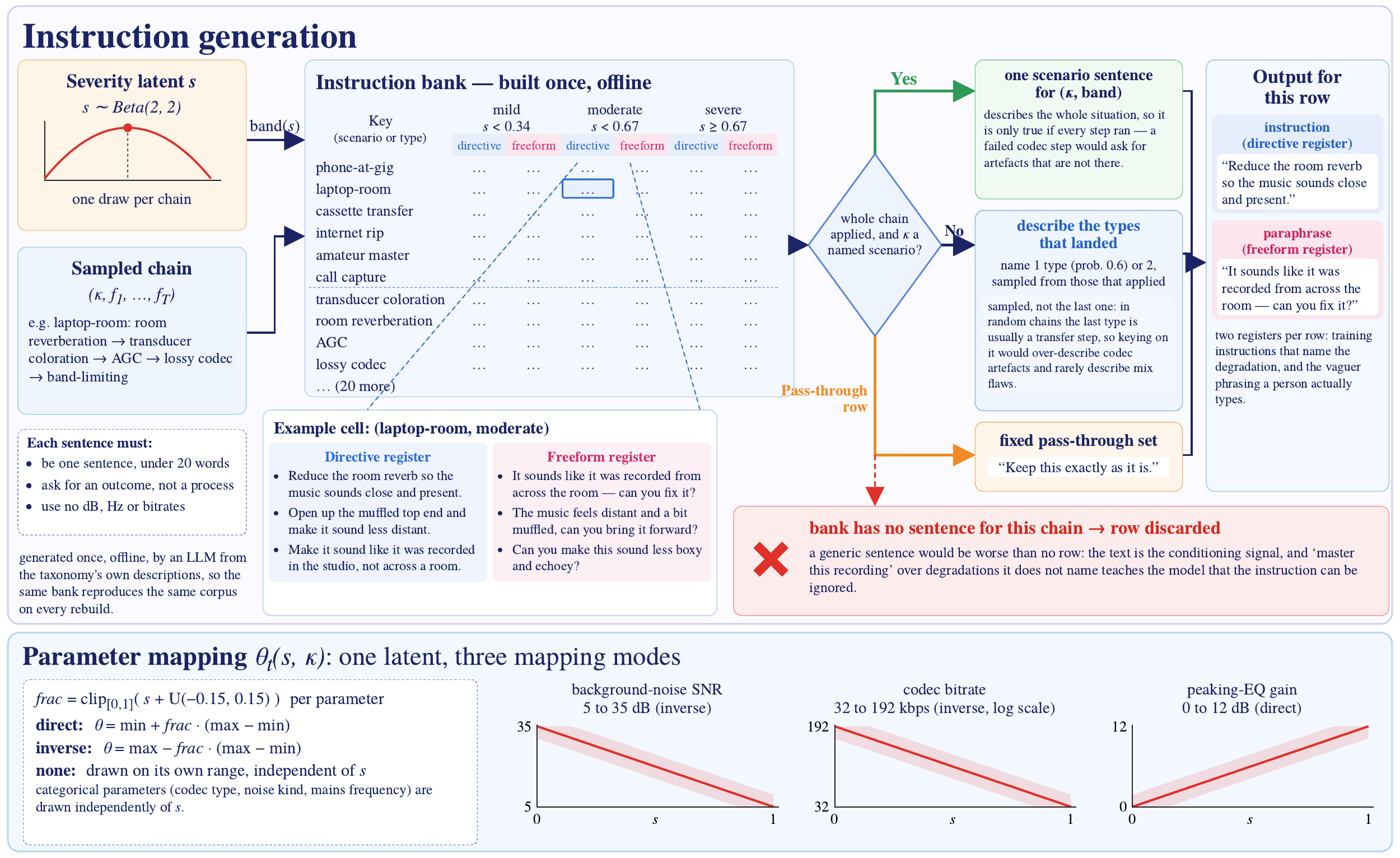}
    \caption{Instruction generation and parameter mapping. Top: each example draws a directive and a freeform instruction from a fixed, offline bank indexed by scenario or degradation type and severity band; a complete scenario chain receives its scenario sentence, otherwise one or two applied types are described, pass-through rows receive a fixed instruction, and chains the bank cannot describe are discarded. Bottom: the severity latent sets every parameter through a direct, inverse or severity-independent mapping (Appendix~\ref{app:severity}).}
    \label{fig:instructions}
\end{figure}
\begin{table}[t]
\centering
\small
\setlength{\tabcolsep}{3pt}
\renewcommand{\arraystretch}{1.05}
\begin{tabular}{@{}llcrrc@{}}
\toprule
& & degradations & \multicolumn{2}{c}{examples} & reference \\
\cmidrule(lr){4-5}
set & degradations & per example & degraded & pass-through & master \\
\midrule
\textsc{SonicMaster}-val  & released corpus         & 1--3       & 3{,}500 & --  & \checkmark \\
\textsc{SonicMaster}-test & released corpus         & 1--3       & 7{,}000 & --  & \checkmark \\
\addlinespace
\textsc{Compound}-val   & compound chains, ours & 1--8 (4.8) & 1{,}253 & 229 & \checkmark \\
\textsc{Compound}-test  & compound chains, ours & 1--8       & 1{,}289 & 261 & \checkmark \\
\addlinespace
\textsc{Wild}             & real, not synthesised   & unknown    &     574 & --  & -- \\
\bottomrule
\end{tabular}
\caption{Evaluation sets. \textsc{SonicMaster} refers to the released corpus of \citet{melechovsky2025sonicmaster} at its published split, containing one to three effects per example and at most one per category. \textsc{Compound} consists of ordered chains of one to eight degradations from the 24 types (mean 4.8); no scenario chain is reachable under this rule, and about $18\%$ of random chains ($133$ of $738$ in validation and test, about $5\%$ of degraded examples) have a composition that is reachable under this rule, ignoring parameter ranges and order. Pass-through examples take the reference master as input and are evaluated separately. \textsc{Wild} comprises real low-production-quality releases without a reference master, so only reference-free metrics apply.}
\label{tab:evalsets}
\end{table}

\section{Implementation details}
\label{app:impl}

Audio is processed as 30-second stereo excerpts at 44.1 kHz ($C = 2$, $T = 30 f_s$) and encoded using the frozen Oobleck autoencoder from Stable Audio Open \citep{evans2024stableaudioopen}, resulting in latents of shape $L \times d = 645 \times 64$. The MM-DiT architecture comprises 6 joint and 18 single blocks, 8 attention heads with dimension 128, and a joint attention dimension of 1024. Instructions are encoded using a frozen FLAN-T5-large model \citep{chung2024flant5}. Training begins from the public SonicMaster checkpoint, proceeding for 10 epochs on the released corpus and then on the union dataset (approximately 192,000 examples, effective batch size 128) for 14,000 steps, the checkpoint behind every reported result, both at a learning rate of $2 \times 10^{-5}$ with 200 warmup steps. MPO (Section~\ref{sec:mpo}) trains on its $10{,}000$ fixed pairs for 4 epochs at $5 \times 10^{-6}$ with a per-GPU batch size of 4 (effective batch size 16), concluding at 2,500 steps. All experiments utilize AdamW optimization on four NVIDIA A100 GPUs. At inference we use $N = 20$ uniform Euler steps with guidance $1.0$, and audio longer than 30\,s is processed as consecutive 30\,s excerpts. The DSP mastering preset is a fixed six-band parametric EQ (low shelf at $50$\,Hz, $-2$\,dB, $Q=0.7$; peak at $300$\,Hz, $-2$\,dB, $Q=1.0$; peak at $3$\,kHz, $+1$\,dB, $Q=0.8$; high shelf at $10$\,kHz, $+2$\,dB, $Q=0.7$; two bands at $0$\,dB) followed by a memoryless $\tanh$ soft clipper above $0.7$ ($-3.1$\,dBFS), after which the output is scaled to the input's peak level. It has no compressor, reverb or loudness normalisation, applies the same processing to every track, and takes no instruction.

\section{Metric settings}
\label{app:metrics}

All signal-based measures use mono audio, obtained by averaging channels, at $44.1$\,kHz. Each paired measure compares the output with the reference decoded from its latent representation.

\paragraph{Mel-SSIM.}
We compute a $128$-band power mel spectrogram using a $2048$-point FFT, a $2048$-sample Hann window, and a hop size of $512$ samples. Each spectrogram is converted to decibels relative to its maximum, floored at $-80$\,dB, and min--max scaled to $[0,1]$. We then compute SSIM using a $7\times7$ uniform window with $K_1=0.01$ and $K_2=0.03$.

\paragraph{Mel-spectral KL.}
We average the same power mel spectrogram over frames to obtain a long-term spectrum, then normalise it to sum to one across the $128$ bands. We compute $\mathrm{KL}(\text{output}\,\|\,\text{reference})$ in nats, using $\epsilon=10^{-10}$ for numerical stability.

\paragraph{Log-spectral distance (LSD).}
We compute the STFT using a $2048$-point FFT, a $2048$-sample Hann window, and a hop size of $512$ samples. For each frame, we take the root mean square across frequency bins of the difference between output and reference magnitudes expressed as $20\log_{10}$ values. We average these distances over frames and report the result in dB.

\section{Training-data composition}
\label{app:composition}
\begin{table}[t]
\centering
\footnotesize
\setlength{\tabcolsep}{5pt}
\resizebox{0.8\textwidth}{!}{%
\begin{tabular}{@{}lcccc@{}}
\toprule
& \textsc{Wild} & \multicolumn{2}{c}{\textsc{Compound} val} & \textsc{SonicMaster} val \\
\cmidrule(lr){2-2}\cmidrule(lr){3-4}\cmidrule(lr){5-5}
training corpus & PQ & mel-SSIM & pass-through & mel-SSIM \\
\midrule
\emph{none} (input)                  & $5.364$          & $0.5955$           & $1.0000$ & $0.6466$ \\
\addlinespace
\textsc{SonicMaster} only            & $5.687_{+0.323}$ & $0.5967_{+0.0013}$ & $0.8015$ & $0.7739_{+0.127}$ \\
\textsc{Compound}$^{\dagger}$   & $5.866_{+0.502}$ & $0.7230_{+0.1276}$ & $0.9822$ & $0.7581_{+0.112}$ \\
\quad\emph{severity per type}      & $5.881_{+0.517}$ & $0.7205_{+0.1250}$ & $0.9804$ & -- \\
union of both                        & $5.807_{+0.443}$ & $0.7177_{+0.1222}$ & $0.9843$ & $0.7734_{+0.127}$ \\
\bottomrule
\end{tabular}}
\caption{Training-data ablation before MPO. Subscripts: change from the unprocessed input. All rows start from the released SonicMaster checkpoint; steps: 11{,}000 (\textsc{SonicMaster}), 4{,}500 (\textsc{Compound} rows), 14{,}000 (union). $^{\dagger}$With 15\% \textsc{SonicMaster} rehearsal. \emph{Severity per type}: one latent per degradation type rather than per chain. Union = \textsc{Prism} w/o MPO (Table~\ref{tab:main}).}
\label{tab:corpus}
\end{table}

Training-data composition influences adaptation to the new corpus and performance on the original domain. Training primarily on the new corpus with $15\%$ rehearsal gives the highest scores on the new validation set ($0.7230$) and \textsc{Wild} ($5.866$). However, it scores $0.7581$ on \textsc{SonicMaster} validation, falling $0.0158$ below the SonicMaster-only model ($0.7739$). Training on both corpora nearly eliminates this gap, reaching $0.7734$, with small decreases on the new validation set ($0.7177$) and \textsc{Wild} ($5.807$). Joint training thus better preserves performance on the original domain while retaining most of the gains on the new data.

\section{Correction by scenario}
\label{sec:scenarios}
Figure~\ref{fig:scenarios} reports \textsc{Compound} validation results by scenario, ordered by input quality. \textsc{Prism} generally achieves larger gains on lower-quality inputs. Across the six scenarios and random chains, mel-SSIM gain is negatively correlated with input quality ($r=-0.90$, Spearman $\rho=-0.86$; descriptive statistics, $n=7$). The three lowest-quality scenarios, phone at a gig ($0.451$), laptop across a room ($0.489$), and call capture ($0.494$), improve by $+0.190$, $+0.166$, and $+0.184$, respectively. Gains are smaller for cassette transfer ($0.620$ input; $+0.088$) and random chains ($0.696$; $+0.063$). Internet rip departs from this trend: despite having the highest input quality, it improves by $+0.108$.

SonicMaster produces small changes across scenarios ($-0.011$ to $+0.026$), with declines in three cases and improvements on only $23.5\%$ of cassette transfers. Trained on independently sampled combinations of up to three effects, it shows limited gains across the evaluated scenarios. However, deeper chains also involve more severe degradation in this corpus, so these results do not isolate the effect of chain depth. Section~\ref{sec:corpus-ablation} examines depth within random chains to address this confound.

On \textsc{Wild} (Figure~\ref{fig:wild-severity}), \textsc{Prism}'s gain decreases from $+0.916$ in the lowest-quality bin to $+0.259$ in the highest, with at least $74\%$ of tracks improving in every bin. The model before MPO shows the same ordering, indicating that this pattern is already present before preference optimisation. SonicMaster's average change becomes negative above an input quality of $5.5$, indicating reduced predicted quality for better-produced tracks.
\section{\textsc{Wild} by genre}
\label{app:wild-genre}

\textsc{Wild} is not filtered by genre and is skewed toward genres in which rough production can be intentional: by MTG-Jamendo genre tags, $33\%$ of its tracks are experimental, $27\%$ electronic and $25\%$ ambient, and $43$ are tagged noise, $18$ drone and $9$ lo-fi; tags overlap. Table~\ref{tab:wild-genre} breaks the result down by tag.

\begin{table}[h]
\centering\footnotesize
\setlength{\tabcolsep}{5pt}
\begin{tabular}{@{}lrcccc@{}}
\toprule
genre tag & $n$ & \textsc{Prism} & w/o MPO & SonicMaster & AudioSR \\
\midrule
all tracks        & 574 & $+0.509$ \scriptsize{(79\%)} & $+0.443$ & $+0.086$ & $+0.084$ \\
\addlinespace
rock              &  75 & $+0.812$ \scriptsize{(89\%)} & $+0.723$ & $+0.399$ & $+0.024$ \\
techno            &  45 & $+0.716$ \scriptsize{(89\%)} & $+0.628$ & $+0.340$ & $+0.059$ \\
pop               &  24 & $+0.693$ \scriptsize{(92\%)} & $+0.589$ & $+0.350$ & $+0.135$ \\
metal             &  52 & $+0.590$ \scriptsize{(85\%)} & $+0.525$ & $-0.068$ & $-0.062$ \\
industrial        &  73 & $+0.498$ \scriptsize{(77\%)} & $+0.436$ & $+0.023$ & $+0.126$ \\
alternative       &  83 & $+0.470$ \scriptsize{(78\%)} & $+0.408$ & $+0.092$ & $+0.121$ \\
ambient           & 143 & $+0.297$ \scriptsize{(73\%)} & $+0.240$ & $-0.120$ & $+0.135$ \\
noise             &  43 & $+0.297$ \scriptsize{(70\%)} & $+0.245$ & $-0.155$ & $+0.157$ \\
experimental      & 189 & $+0.269$ \scriptsize{(68\%)} & $+0.212$ & $-0.145$ & $+0.096$ \\
electronic        & 155 & $+0.262$ \scriptsize{(67\%)} & $+0.213$ & $-0.206$ & $+0.056$ \\
dark ambient      &  47 & $+0.174$ \scriptsize{(62\%)} & $+0.116$ & $-0.380$ & $-0.020$ \\
\addlinespace
excl.\ noise, lo-fi, drone, dark ambient & 466 & $+0.554$ \scriptsize{(81\%)} & $+0.487$ & $+0.147$ & $+0.088$ \\
\bottomrule
\end{tabular}
\caption{Change in predicted production quality (Audiobox PQ) on \textsc{Wild} by MTG-Jamendo genre tag. Tags overlap, so a track counts toward every genre it carries; lo-fi ($n=9$) and drone ($n=18$) have no row of their own but are removed in the last row. Parentheses give the fraction of tracks \textsc{Prism} improves. Rows with fewer than about 50 tracks are noisy.}
\label{tab:wild-genre}
\end{table}
\textsc{Prism} improves predicted production quality across all genres, although the gains vary substantially. The largest gains occur in conventionally produced music, including rock ($+0.812$) and techno ($+0.716$), with nearly nine in ten tracks improving. Gains are smallest ($+0.17$ to $+0.30$) for dark ambient, electronic, experimental, ambient and noise, a group with substantial tag overlap in which rough textures may be intentional. SonicMaster reduces predicted quality in all five genres, with the largest decline in dark ambient ($-0.380$). Excluding tracks tagged as noise, lo-fi, drone or dark ambient increases \textsc{Prism}'s gain from $+0.509$ to $+0.554$ ($n = 466$; $81\%$ of tracks improved), while its advantage over SonicMaster remains substantial ($+0.147$ on this subset).

\textsc{Prism} also outperforms its counterpart before preference optimisation in every row, with additional gains ranging from $+0.049$ for electronic to $+0.104$ for pop. These gains are therefore not limited to genres in which the supervised model already performs well. However, MPO ranks candidates partly using the same predictor used for this evaluation. Consistent gains across genres are thus expected and do not provide independent evidence of perceptual improvement. The listening study in Section~\ref{sec:listening} includes only five \textsc{Wild} items, too few to test whether these gains are audible; on those five, listeners split evenly between \textsc{Prism} and SonicMaster.

\section{Disagreement between fidelity metrics}
\label{app:distribution}

Multiple fidelity measures are needed because they capture different aspects of audio quality, as illustrated by two contrasting results in Table~\ref{tab:distributional}. AudioSR achieves the largest reduction in LSD among the baselines ($-5.397$) and improves PANNs FD ($-2.057$), yet leaves mel-spectral KL nearly unchanged ($+0.004$). Its CLAP-FAD ($0.175$) is also worse than that of the unprocessed input. These results suggest that high-frequency extension improves band-wise spectral fidelity without correcting tonal balance, defined as the distribution of energy across frequency bands. The improvement in PANNs FD also contrasts with the greater divergence from reference masters measured by CLAP-FAD. Conversely, the model trained exclusively on \textsc{SonicMaster} yields the largest increase in LSD ($+1.806$), despite improving both KL divergences. Together, these findings show that improvements in band-wise spectral fidelity need not coincide with improvements in tonal balance or learned representations, and that the two encoders can assess the same outputs differently. Brightness and bandwidth do not explain the production-quality gains. Text2FX raises the spectral
centroid by $2.2$\,kHz and the roll-off frequency by $4.6$\,kHz yet loses $0.39$ in production
quality, and AudioSR extends bandwidth by $5.9$\,kHz for a gain of $0.08$, whereas \textsc{Prism}
moves the centroid by $0.11$\,kHz and the roll-off by $0.54$\,kHz.
\section{Degradation-specific instruction following}
\label{app:compliance}

We test whether naming a degradation in the instruction causes the model to prioritise its correction. We map fifteen degradation types to four signal descriptors: high-frequency roll-off (band-limiting, lossy codec, loss of air), spectral centroid (dull top end, excess brightness, low-mid build-up, upper-range roll-off, thin low-mids, transducer coloration), crest factor (over-compression, over-limiting, transient softening, digital clipping, harmonic saturation), and RMS level (low programme level). We exclude background noise, mains hum, room reverberation, dropouts, and stereo-width error.

For a descriptor $g$, compliance is
\begin{equation}
    \operatorname{Comp}_g
    = 1 - \frac{|g(\hat y) - g(y^\star)|}
                    {|g(x) - g(y^\star)|},
\end{equation}
the fraction of the input's deviation from the reference removed by the model. We name one degradation in each chain and compare its compliance with that of unnamed degradations in the same chain.

Across $1{,}721$ matched pairs, \textsc{Prism} achieves median compliance of $+0.483$ for named degradations and $+0.478$ for unnamed degradations. Named degradations score higher in $742$ pairs and unnamed degradations in $726$, with $253$ ties, mostly due to the roll-off descriptor's discrete FFT-bin resolution. Excluding ties, named degradations score higher in $50.5\%$ of pairs for \textsc{Prism}, $50.2\%$ for the supervised model ($745$ versus $739$; $237$ ties), and $50.7\%$ for the released SonicMaster checkpoint ($849$ versus $825$; $47$ ties). These results provide no evidence that naming a degradation selectively improves its correction under the evaluated descriptors.

Classifier-free guidance does not improve selectivity. As the guidance scale increases from $1.5$ to $5.0$ for the supervised model, median compliance remains equal for named and unnamed degradations and falls from $+0.452$ to $+0.209$. This is consistent with the model not having been trained with text conditioning omitted.
\section{Model details}
\label{app:model}

Instruction tokens enter the joint blocks as a sequence. They are also mean-pooled using the token mask and projected, together with a learned embedding of excerpt duration, to form the text component of the pooled modulation vector. This component is concatenated with a pooled audio projection and passed through a final fusion layer.

During supervised training, the audio branch receives the first third of the reference master and is dropped with probability $0.75$. During preference optimisation and all evaluation, it receives zeros. Supervised training therefore provides reference information that is unavailable at evaluation. The SonicMaster checkpoint uses the same arrangement, so this conditioning setup is shared by both models. We retain the architecture and conditioning scheme of the initial checkpoint; differences between that checkpoint and \textsc{Prism} arise from the training data and schedule.
\section{Preference optimisation details}
\label{app:mpo}

We selected $K=5$ and $\tau=0.2$ by examining candidate-score variation across values of $\tau$ on a held-out training probe. Small values of $\tau$ produce nearly indistinguishable candidates, whereas large values produce outputs that no longer resemble alternative masters of the same input. MPO uses $10{,}000$ examples from a pool of $27{,}013$ examples drawn exclusively from our training corpus, with no examples from the released corpus. \rev{15.0\% of the pool are pass-through examples.} We select the first 10,000 entries from a round-robin ordering over (scenario, severity band) groups to cover different scenarios and severities\rev{, which leaves 455 pass-through examples (4.5\%) among them}. Candidates are generated once using the supervised model, and preference pairs are fixed before optimisation.

The standardised winner--loser gap in the combined score has a mean of $1.95$, a median of $2.02$, a tenth percentile of $1.14$, and a minimum of $0.108$. No examples are discarded. Because scores are standardised within each candidate set, these gaps reflect differences relative to the within-set variation, rather than large absolute differences.

In raw units, preferred candidates exceed rejected candidates by an average of $0.098$ in production quality (median $0.063$) and $0.0096$ in mel-SSIM (median $0.0074$). The pairs therefore capture fine-grained preferences between alternative masters of the same input rather than contrasts with gross failures. Although the production-quality gaps are small relative to the predictor's range, they are large relative to the variation within each candidate set.

\section{Frontier details}
\label{app:frontier}

\begin{table}[t]
\centering\small
\begin{tabular}{lrrc}
\toprule
input & input PQ & $n$ & PQ added by MPO \\
\midrule
\textsc{Wild}, PQ $<4.5$        & $4.13$ & $93$  & $+0.100$ \scriptsize{$[+0.083, +0.118]$} \\
\textsc{Wild}, PQ $4.5$--$5.0$  & $4.77$ & $95$  & $+0.072$ \scriptsize{$[+0.057, +0.088]$} \\
\textsc{Wild}, PQ $5.0$--$5.5$  & $5.25$ & $156$ & $+0.059$ \scriptsize{$[+0.048, +0.069]$} \\
\textsc{Wild}, PQ $5.5$--$6.0$  & $5.70$ & $109$ & $+0.068$ \scriptsize{$[+0.058, +0.078]$} \\
\textsc{Wild}, PQ $\ge 6.0$     & $6.63$ & $121$ & $+0.044$ \scriptsize{$[+0.037, +0.052]$} \\
\midrule
\textsc{Compound} val, degraded & $6.84$ & $1{,}253$ & $+0.061$ \\
\textsc{Compound} val, pass-through & $8.19$ & $229$ & $+0.013$ \\
\bottomrule
\end{tabular}
\caption{Production quality added by preference optimisation (\textsc{Prism} minus the pre-MPO model, on the same item), by the quality of the input, measured on the evaluated excerpt (\textsc{Wild} was selected on a different, centred $60$\,s excerpt; Section~\ref{sec:experiments}). Brackets are 95\%
paired bootstrap intervals over tracks. Per track on \textsc{Wild}, input quality and added quality are anticorrelated (Spearman $\rho = -0.22$, $p < 10^{-7}$, $n = 574$).}
\label{tab:dose}
\end{table}

Checkpoints at 800, 1,500, and 2,500 steps achieve (pass-through fidelity, \textsc{Wild} PQ) values of $(0.9805, 5.859)$, $(0.9785, 5.870)$, and $(0.9779, 5.873)$, respectively, against $(0.9843, 5.807)$ before MPO. By step 800, about three-quarters of the gain and over half of the preservation cost are realised. A gentler pilot schedule ($5 \times 10^{-7}$ for 2 epochs instead of $5 \times 10^{-6}$ for 4), run first and also scored on \textsc{Wild} before the final schedule was chosen, achieves $(0.9834, 5.819)$, intermediate between the supervised model and \textsc{Prism}, consistent with the learning rate setting the operating point along the same trade-off. Across all 25 saved checkpoints, validation mel-SSIM stays between $0.7175$ and $0.7187$, and pass-through fidelity declines from $0.983$ to $0.978$. Audiobox content enjoyment and content usefulness, which MPO does not rank but which share the PQ predictor's backbone, increase on both evaluation sets: by $+0.045$ and $+0.042$ on \textsc{Compound} validation, and by $+0.060$ and $+0.088$ on \textsc{Wild}. Audiobox production complexity, which measures the number of audio components in the scene rather than the amount of processing, changes in opposite directions on the two sets ($+0.191 \to +0.168$ on \textsc{Compound} validation, $+0.348 \to +0.362$ on \textsc{Wild}); we do not interpret it as evidence about mastering. All four paired changes from MPO are significant under a paired bootstrap over \compound test rows:
LSD $-0.177$ [$-0.211$, $-0.144$], mel-spectral KL $-0.0040$ [$-0.0062$, $-0.0018$], PANNs KL
$-0.0023$ [$-0.0043$, $-0.0003$] and mel-SSIM $+0.0014$ [$+0.0008$, $+0.0019$]. CLAP-FAD moves from
$0.033$ to $0.030$, within its window noise.

\section{Listening study details}
\label{app:listening}

\paragraph{Protocol.} Fifteen trials in a fixed order, no training phase and no reference. Each trial plays the same input track processed by \prism, SonicMaster and AudioSR as three players marked A, B and C, and asks which version has the best production and mastering quality. Exactly one answer is required. Participants were asked to use headphones and could replay each version as often as they liked. Ten participants, all with mixing or mastering experience, answered all 15 trials. The median session took $18$ minutes, with a range of $4$ to $140$ minutes; the form recorded no demographic data. Stimuli are the raw system outputs and are not loudness-matched.

\paragraph{Items.} Ten items were drawn from \compound test and five from \wild, before any responses were collected (Table~\ref{tab:listening-items}). The \compound items carry synthetic chains for which a reference master exists, although listeners never heard it. The \wild items are real low-production-quality releases with no reference.

\paragraph{Label assignment.} The map from system to label was drawn once per trial and held fixed across listeners, so label position is a property of the item and not of the listener. The draw was not balanced across systems: over the 15 trials \prism appeared as A, B and C on 3, 6 and 6 trials, SonicMaster on 8, 0 and 7, and AudioSR on 4, 9 and 2. Two checks suggest this does not drive the result. Listeners showed no preference among the three labels ($52$ A, $44$ B, $54$ C; $\chi^2 = 1.12$, $p = 0.57$), and on \compound test \prism was chosen in $90.0\%$, $90.0\%$ and $80.0\%$ of judgements in the trials where it sat at A, B and C. A balanced assignment, randomised per listener, would be better and we would use one in a larger study.

\paragraph{Statistics.} Each judgement is nested in a listener and in an item, so a binomial test over the 150 judgements would overstate precision. We report 95\% percentile intervals from a bootstrap that resamples listeners and items together, with $50{,}000$ replicates. Bootstrap $p$-values for \prism against chance ($1/3$) are $p < 10^{-4}$ over all items, $p < 10^{-4}$ on \compound test and $p = 0.26$ on \wild. A listener-level sign test agrees: all ten listeners chose \prism above chance overall and on \compound test ($p = 0.001$, one-sided), and seven of ten did so on \wild ($p = 0.17$). Dropping AudioSR and counting only head-to-head judgements, \prism beats SonicMaster on $106$ of $135$ overall ($78.5\%$), $85$ of $93$ on \compound test ($91.4\%$) and $21$ of $42$ on \wild ($50.0\%$).

\paragraph{Duplicate response vectors.} Two of the ten response vectors agree on all 15 trials, one submitted from a phone and one from a desktop browser. We cannot tell whether this is one participant submitting twice or two participants who happened to agree, and we report all ten. Dropping one of the pair changes little: \prism is chosen in $69.6\%$ of judgements overall, $83.3\%$ on \compound test and $42.2\%$ on \wild.

\rev{\paragraph{Second test: \prism{} against \prism{} w/o MPO.} The second test uses the same 15 items. Each trial plays the \prism{} and \prism{} w/o MPO outputs for one input, and listeners choose the better one. All clips are 30\,s long and normalised to $-23$\,LUFS (ITU-R BS.1770). Trial order and the order of the two options are shuffled per listener. Nine listeners answered all 15 trials, giving 135 judgements. The intervals in Table~\ref{tab:mpo_listening} come from the same bootstrap over listeners and items as in the first study.}

\begin{table}[t]
\centering\small
\setlength{\tabcolsep}{6pt}
\begin{tabular}{@{}llccc@{}}
\toprule
& & \multicolumn{3}{c}{votes (of 10)} \\
\cmidrule(lr){3-5}
trial & source item & AudioSR & SonicMaster & \textsc{Prism} \\
\midrule
\multicolumn{5}{@{}l}{\compound test} \\
t01 & \texttt{04\_279604\_c1\_v1}   & 0 & 1 & 9 \\
t02 & \texttt{07\_884407\_c1\_v1}   & 0 & 0 & 10 \\
t03 & \texttt{17\_1095717\_c0\_v1}  & 1 & 2 & 7 \\
t04 & \texttt{21\_1216121\_c0\_v1}  & 1 & 3 & 6 \\
t05 & \texttt{26\_75226\_c1\_v0}    & 0 & 0 & 10 \\
t06 & \texttt{27\_1216127\_c1\_v1}  & 2 & 0 & 8 \\
t07 & \texttt{27\_303227\_c1\_v1}   & 0 & 0 & 10 \\
t08 & \texttt{28\_1216128\_c2\_v0}  & 1 & 1 & 8 \\
t09 & \texttt{28\_944928\_c1\_v0}   & 0 & 1 & 9 \\
t10 & \texttt{34\_457234\_c2\_v0}   & 2 & 0 & 8 \\
\addlinespace
\multicolumn{5}{@{}l}{\wild} \\
t11 & \texttt{04\_1399804}          & 1 & 4 & 5 \\
t12 & \texttt{12\_1033912}          & 2 & 6 & 2 \\
t13 & \texttt{27\_785627}           & 2 & 4 & 4 \\
t14 & \texttt{42\_1097842}          & 2 & 6 & 2 \\
t15 & \texttt{45\_1012345}          & 1 & 1 & 8 \\
\midrule
\multicolumn{2}{@{}l}{total} & 15 & 29 & 106 \\
\bottomrule
\end{tabular}
\caption{Per-item votes in the listening study. Each row is one input track processed by the three systems; ten listeners each chose one version. \textsc{Prism} is the modal choice on all ten \compound test items and on two of the five \wild items, and is tied with SonicMaster on a third (t13).}
\label{tab:listening-items}
\end{table}

\begin{table}[t]
\centering\small
\setlength{\tabcolsep}{6pt}
\begin{tabular}{@{}lccccccccccc@{}}
\toprule
listener & 1 & 2 & 3 & 4 & 5 & 6 & 7 & 8 & 9 & 10 & mean \\
\midrule
\prism (of 15)      & 12 & 12 & 7 & 10 & 11 & 13 & 9 & 14 & 7 & 11 & $10.6$ \\
SonicMaster         & 3  & 3  & 1 & 5  & 4  & 2  & 6 & 0  & 4 & 1  & $2.9$ \\
AudioSR             & 0  & 0  & 7 & 0  & 0  & 0  & 0 & 1  & 4 & 3  & $1.5$ \\
\bottomrule
\end{tabular}
\caption{Per-listener choices over the 15 trials. Chance is $5$ of $15$. Every listener chose \textsc{Prism} more often than chance. Listeners 1 and 2 are the identical pair discussed above. Listeners 3 and 9 account for $11$ of the $15$ AudioSR votes.}
\label{tab:listening-listeners}
\end{table}

\section{Probing analysis: details}
\label{app:probe}

\subsection{Setup}
\label{app:probe-setup}

\paragraph{Models and features.}
Both models use the \sonicmaster backbone: a flow-matching transformer with a FLAN-T5-large text encoder, six double-stream blocks (D0 to D5) followed by 18 single-stream blocks (S0 to S17), hidden size 1024 (8 heads of size 128), 645 audio tokens per clip and a 64-channel latent input. %
Ours is the final checkpoint after preference optimization; \sonicmaster is the released checkpoint.
All weights are frozen.
A forward hook on each block stores the hidden states of the audio tokens, and we average them over the 645 tokens.
This gives one 1024-dimensional vector per clip and block.
The instruction is left empty, because it names the degradations, and chunk-continuity conditioning is not used.

\paragraph{Flow time.}
We read the features at $t\in\{0, 0.25, 0.5, 0.75, 1\}$.
As in training, the input at $t$ is $(1-t)\,\mathbf{z}_{\mathrm{deg}}+t\,\mathbf{z}_{\mathrm{ref}}$, where $\mathbf{z}_{\mathrm{deg}}$ and $\mathbf{z}_{\mathrm{ref}}$ are the latents of the degraded clip and of its reference master.
So $t{=}0$ is the degraded input and $t{=}1$ is the reference itself.
We fit a separate probe at each $t$.

\paragraph{Probes.}
For each block (and each $t$) we fit one multi-label logistic regression with 1024 inputs and five sigmoid outputs, one per group.
Features are standardized.
We train with full-batch gradient descent for 400 epochs, learning rate 0.5, weight decay $10^{-3}$ and seed 0.
The settings are the same for every model, block and $t$.

\paragraph{Data.}
Each model's probes are trained on 10{,}000 clips sampled (seed 0) from that model's training corpus.
A further 100 clips are used only for the check in Appendix~\ref{app:probe-checks}.
We test on the \sonicmaster test split (7{,}000 clips) and on our chain test split (1{,}550 clips). %

\paragraph{Labels.}
We use the five groups of \sonicmaster: EQ, dynamics, reverb, amplitude and stereo.
A clip can belong to several groups.
For chains, 19 of our 24 degradation types map to one of these groups.
The other five (wow/flutter, hum, codec, dropouts and noise) fall outside all five groups and count as negatives; the three further types with no counterpart in the SonicMaster bank (automatic gain control, over-limiting and harmonic saturation; Section~\ref{sec:synthesis}) do map to a group.; 1.36\% of the chain training clips contain only such types and so have no positive label.
For \sonicmaster, its fine-grained tags map to the same five groups.
Its data pipeline also applies a clipping pass that the tags do not record; we add it to the amplitude label so that these clips are not marked negative by mistake.

\paragraph{Metrics.}
We report average precision (AP) per group; our implementation matches scikit-learn's \texttt{average\_precision\_score}.
The base rate $\pi$ of a group is close to the AP of a random ranking, so every AP must be read against the base rate of its own test set (Table~\ref{tab:probe-base}).
To compare across test sets we use chance-corrected AP, $\mathrm{cAP}=(\mathrm{AP}-\pi)/(1-\pi)$, averaged over the five groups.

\begin{table}[ht]
\centering
\small
\caption{Base rates (fraction of clips that contain each group) in the two test sets.}
\label{tab:probe-base}
\begin{tabular}{@{}lccccccc@{}}
\toprule
Test set & Clips & EQ & Dyn. & Rev. & Amp. & Stereo & Mean \\
\midrule
Chain test set & 1{,}550 & .770 & .588 & .137 & .259 & .113 & .373 \\
\sonicmaster{} test set & 7{,}000 & .584 & .235 & .382 & .286 & .149 & .327 \\
\bottomrule
\end{tabular}
\end{table}

\subsection{Checks}
\label{app:probe-checks}

\paragraph{Probes against shuffled labels.}
A probe can score above the base rate by fitting noise, and taking the best of 24 blocks adds a further upward bias. We therefore refit every probe on shuffled labels (five shuffles), in the spirit of control tasks \citep{hewitt2019designing}.
On the 100 held-out clips, we compare each group's best AP over the 24 blocks with the same statistic under shuffled labels, and call a group decodable if the gap is at least 0.15 (Table~\ref{tab:probe-null}). %
Nine of the ten tests pass.
The exception is EQ for our model, where the test cannot pass: 82 of these 100 clips carry EQ, so shuffled-label probes already reach 0.947, and no AP can exceed that by 0.15.
On the full chain test set the same group reaches 0.987 at S13, against a base rate of 0.770 (Table~\ref{tab:probe}).

\begin{table}[ht]
\centering
\small
\caption{Decodability check on the 100 held-out clips. Base: base rate in these clips. Shuffled: best AP over the 24 blocks for probes fit on shuffled labels. Best: best AP over the 24 blocks with the true labels, reached at the given block. Decodable: Best $-$ Shuffled $\ge 0.15$.}
\label{tab:probe-null}
\begin{tabular}{@{}llcccccc@{}}
\toprule
Model & Group & Base & Shuffled & Best & Block & Gap & Decodable \\
\midrule
Ours & EQ & .820 & .947 & .992 & S16 & .045 & no \\
Ours & Dynamics & .590 & .764 & .973 & S17 & .209 & yes \\
Ours & Reverb & .090 & .309 & 1.000 & D4 & .691 & yes \\
Ours & Amplitude & .270 & .469 & .929 & S5 & .460 & yes \\
Ours & Stereo & .120 & .261 & .860 & S4 & .599 & yes \\
\midrule
\sonicmaster{} & EQ & .640 & .690 & .980 & S8 & .290 & yes \\
\sonicmaster{} & Dynamics & .180 & .369 & .997 & S10 & .628 & yes \\
\sonicmaster{} & Reverb & .340 & .468 & .999 & S13 & .531 & yes \\
\sonicmaster{} & Amplitude & .300 & .436 & .999 & S17 & .563 & yes \\
\sonicmaster{} & Stereo & .100 & .290 & .973 & S8 & .683 & yes \\
\bottomrule
\end{tabular}
\end{table}

\paragraph{Stereo on chains is at chance.}
\sonicmaster's stereo AP on the chain test set is 0.130, against a base rate of 0.113.
To see whether this differs from chance, we scored 20{,}000 random rankings of a test set with the same size and base rate.
Their AP is 0.117 $\pm$ 0.009 (mean $\pm$ s.d.), and 8\% of them reach 0.130 or more, so this probe does no better than a random ranking.
Its dynamics AP (0.644, base rate 0.588) is higher than all 20{,}000 random rankings, so dynamics is above chance, but only slightly (cAP 0.14).

\paragraph{Choice of block.}
Table~\ref{tab:probe} reports every pair at the same block, S13, so that no block is chosen per row on test data. S13 is the best block for \sonicmaster on chains, so this choice gives the baseline its best case in the cross-corpus comparison.
The best block per pair (bold in Tables~\ref{tab:probe-depth-chain} and~\ref{tab:probe-depth-sm}) is S9 for ours on its own corpus (mean AP 0.935), S12 for ours on the other corpus (0.772), S15 for \sonicmaster on its own corpus (0.982, tied with S12 and S13 at three decimals) and S13 for \sonicmaster on the other corpus (0.599).
S13 is within 0.010 mean AP of each.

\subsection{Full results}
\label{app:probe-results}

\paragraph{Depth.}
Tables~\ref{tab:probe-depth-chain} and~\ref{tab:probe-depth-sm} give AP for every block at $t{=}0$.
On its own corpus, each model's probe is well above chance from the first block and comes within 0.03 mean AP of its best block early, by S0 for \sonicmaster and by S6 for ours.
On the other corpus, both probes start near chance and peak later, at S12 (ours) and S13 (\sonicmaster).
The per-group columns show where the cross-corpus gap comes from: \sonicmaster's stereo AP on chains never exceeds 0.212 at any block (base rate 0.113), while our model's stereo AP on the \sonicmaster test set reaches 0.874 at S13 (base rate 0.149).

\begin{table}[ht]
\centering
\scriptsize
\setlength{\tabcolsep}{3.2pt}
\caption{AP by block on the chain test set ($t{=}0$). Left: our model, probe trained on its own corpus. Right: \sonicmaster, probe trained on its own corpus (so tested on the other corpus). Bold: best block by mean AP.}
\label{tab:probe-depth-chain}
\begin{tabular}{@{}l cccccc @{\hspace{10pt}} cccccc@{}}
\toprule
& \multicolumn{6}{c}{Ours (own corpus)} & \multicolumn{6}{c}{\sonicmaster{} (other corpus)} \\
\cmidrule(lr){2-7}\cmidrule(l){8-13}
Block & EQ & Dyn. & Rev. & Amp. & Ste. & mAP & EQ & Dyn. & Rev. & Amp. & Ste. & mAP \\
\midrule
D0 & .723 & .614 & .843 & .816 & .820 & .763 & .940 & .460 & .175 & .516 & .083 & .435 \\
D1 & .978 & .646 & .839 & .699 & .790 & .790 & .937 & .463 & .153 & .577 & .078 & .442 \\
D2 & .980 & .673 & .845 & .820 & .815 & .827 & .934 & .469 & .135 & .583 & .075 & .439 \\
D3 & .824 & .678 & .841 & .738 & .846 & .785 & .936 & .466 & .141 & .608 & .080 & .446 \\
D4 & .897 & .731 & .906 & .770 & .769 & .815 & .940 & .520 & .192 & .641 & .080 & .475 \\
D5 & .899 & .792 & .945 & .785 & .864 & .857 & .949 & .509 & .419 & .570 & .090 & .507 \\
\midrule
S0 & .985 & .797 & .954 & .821 & .874 & .886 & .902 & .498 & .452 & .582 & .117 & .510 \\
S1 & .925 & .957 & .951 & .799 & .880 & .902 & .872 & .532 & .531 & .624 & .124 & .536 \\
S2 & .933 & .813 & .953 & .876 & .882 & .891 & .900 & .542 & .566 & .619 & .164 & .558 \\
S3 & .945 & .820 & .953 & .884 & .887 & .898 & .896 & .542 & .567 & .574 & .212 & .558 \\
S4 & .949 & .847 & .951 & .885 & .879 & .902 & .901 & .548 & .582 & .571 & .159 & .552 \\
S5 & .960 & .871 & .966 & .828 & .838 & .893 & .895 & .561 & .610 & .558 & .104 & .546 \\
S6 & .961 & .886 & .962 & .888 & .850 & .910 & .898 & .628 & .613 & .579 & .101 & .564 \\
S7 & .969 & .900 & .969 & .837 & .874 & .910 & .907 & .665 & .707 & .566 & .102 & .589 \\
S8 & .970 & .903 & .973 & .852 & .845 & .909 & .899 & .657 & .695 & .590 & .093 & .587 \\
S9 & .986 & .967 & .968 & .891 & .861 & \textbf{.935} & .901 & .649 & .709 & .576 & .107 & .588 \\
S10 & .971 & .904 & .969 & .893 & .863 & .920 & .909 & .659 & .725 & .585 & .108 & .597 \\
S11 & .988 & .906 & .968 & .839 & .872 & .914 & .907 & .632 & .725 & .532 & .123 & .584 \\
S12 & .988 & .896 & .970 & .834 & .844 & .906 & .911 & .631 & .737 & .557 & .127 & .593 \\
S13 & .987 & .971 & .978 & .843 & .848 & .925 & .908 & .644 & .764 & .551 & .130 & \textbf{.599} \\
S14 & .864 & .971 & .978 & .857 & .882 & .910 & .886 & .603 & .755 & .553 & .118 & .583 \\
S15 & .833 & .971 & .978 & .893 & .876 & .910 & .870 & .589 & .748 & .551 & .118 & .575 \\
S16 & .987 & .972 & .978 & .839 & .874 & .930 & .864 & .605 & .769 & .554 & .095 & .578 \\
S17 & .987 & .971 & .980 & .805 & .862 & .921 & .899 & .610 & .756 & .554 & .097 & .583 \\
\midrule
\textit{chance} & \textit{.770} & \textit{.588} & \textit{.137} & \textit{.259} & \textit{.113} & \textit{.373} & \textit{.770} & \textit{.588} & \textit{.137} & \textit{.259} & \textit{.113} & \textit{.373} \\
\bottomrule
\end{tabular}
\end{table}

\begin{table}[ht]
\centering
\scriptsize
\setlength{\tabcolsep}{3.2pt}
\caption{AP by block on the \sonicmaster test set ($t{=}0$). Left: \sonicmaster, probe trained on its own corpus. Right: our model, probe trained on its own corpus (so tested on the other corpus). Bold: best block by mean AP (three blocks tie for \sonicmaster at three decimals).}
\label{tab:probe-depth-sm}
\begin{tabular}{@{}l cccccc @{\hspace{10pt}} cccccc@{}}
\toprule
& \multicolumn{6}{c}{\sonicmaster{} (own corpus)} & \multicolumn{6}{c}{Ours (other corpus)} \\
\cmidrule(lr){2-7}\cmidrule(l){8-13}
Block & EQ & Dyn. & Rev. & Amp. & Ste. & mAP & EQ & Dyn. & Rev. & Amp. & Ste. & mAP \\
\midrule
D0 & .666 & .443 & .784 & .912 & .981 & .757 & .643 & .196 & .424 & .532 & .212 & .401 \\
D1 & .737 & .495 & .841 & .948 & .981 & .800 & .766 & .205 & .505 & .469 & .446 & .479 \\
D2 & .782 & .572 & .868 & .947 & .981 & .830 & .771 & .216 & .529 & .651 & .407 & .515 \\
D3 & .789 & .562 & .875 & .949 & .986 & .832 & .714 & .217 & .553 & .475 & .427 & .477 \\
D4 & .818 & .701 & .950 & .960 & .993 & .884 & .756 & .241 & .727 & .638 & .228 & .518 \\
D5 & .860 & .883 & .992 & .985 & .993 & .943 & .775 & .398 & .844 & .627 & .603 & .649 \\
\midrule
S0 & .903 & .886 & .996 & .990 & .992 & .953 & .795 & .366 & .869 & .620 & .625 & .655 \\
S1 & .926 & .918 & .996 & .990 & .993 & .965 & .765 & .411 & .893 & .578 & .692 & .668 \\
S2 & .931 & .916 & .996 & .990 & .992 & .965 & .732 & .381 & .896 & .640 & .582 & .646 \\
S3 & .935 & .916 & .996 & .990 & .993 & .966 & .748 & .368 & .893 & .644 & .570 & .644 \\
S4 & .937 & .916 & .997 & .988 & .993 & .966 & .782 & .408 & .905 & .643 & .360 & .620 \\
S5 & .940 & .932 & .998 & .986 & .993 & .970 & .775 & .546 & .906 & .600 & .507 & .667 \\
S6 & .948 & .955 & .998 & .986 & .994 & .976 & .782 & .545 & .917 & .653 & .451 & .670 \\
S7 & .954 & .959 & .998 & .985 & .993 & .978 & .762 & .554 & .930 & .646 & .431 & .665 \\
S8 & .955 & .959 & .998 & .983 & .994 & .978 & .740 & .547 & .941 & .680 & .412 & .664 \\
S9 & .955 & .959 & .998 & .982 & .993 & .978 & .796 & .540 & .938 & .678 & .319 & .654 \\
S10 & .957 & .958 & .998 & .981 & .992 & .977 & .761 & .527 & .944 & .651 & .365 & .650 \\
S11 & .956 & .962 & .997 & .983 & .994 & .979 & .804 & .545 & .955 & .622 & .654 & .716 \\
S12 & .960 & .964 & .997 & .995 & .993 & \textbf{.982} & .832 & .539 & .956 & .683 & .850 & \textbf{.772} \\
S13 & .961 & .963 & .997 & .995 & .993 & \textbf{.982} & .814 & .579 & .956 & .594 & .874 & .764 \\
S14 & .960 & .962 & .997 & .994 & .993 & .981 & .770 & .558 & .956 & .631 & .747 & .733 \\
S15 & .960 & .961 & .997 & .997 & .993 & \textbf{.982} & .764 & .496 & .949 & .584 & .615 & .682 \\
S16 & .960 & .959 & .997 & .997 & .993 & .981 & .810 & .515 & .924 & .528 & .467 & .649 \\
S17 & .957 & .958 & .997 & .997 & .992 & .981 & .805 & .458 & .924 & .509 & .457 & .630 \\
\midrule
\textit{chance} & \textit{.584} & \textit{.235} & \textit{.382} & \textit{.286} & \textit{.149} & \textit{.327} & \textit{.584} & \textit{.235} & \textit{.382} & \textit{.286} & \textit{.149} & \textit{.327} \\
\bottomrule
\end{tabular}
\end{table}

\paragraph{Flow time.}
Table~\ref{tab:probe-flow} fixes each pair at its best block at $t{=}0$ and moves along the flow path.
For all four pairs AP is highest at $t{=}0$.
For the two own-corpus pairs it changes little up to $t{=}0.5$ and drops mostly between $t{=}0.75$ and $t{=}1$.
Our cross-corpus pair falls more steadily, and \sonicmaster's cross-corpus pair is not monotone (0.462 at $t{=}0.5$, 0.464 at $t{=}0.75$).
At $t{=}1$ the input is the reference, and all 20 group APs are within 0.04 of their base rates.
The largest gap is stereo on the \sonicmaster test set: 0.186 for \sonicmaster's probe and 0.180 for ours, against a base rate of 0.149.
This gap is small but real, since 20{,}000 random rankings of that test set give 0.150 $\pm$ 0.004.
The input at $t{=}1$ depends only on the reference, so in that test set the clips with a stereo label differ from the others even in their reference audio.
On the chain test set, both models' stereo probes stay at chance at $t{=}1$ (0.114 for ours and 0.119 for \sonicmaster's, base rate 0.113).

\begin{table}[ht]
\centering
\small
\setlength{\tabcolsep}{4.5pt}
\caption{AP along the flow path, each pair fixed at its best block at $t{=}0$. The input at $t$ is $(1-t)\,\mathbf{z}_{\mathrm{deg}}+t\,\mathbf{z}_{\mathrm{ref}}$, so at $t{=}1$ it is the reference master.}
\label{tab:probe-flow}
\begin{tabular}{@{}lccccccc@{}}
\toprule
$t$ & EQ & Dyn. & Rev. & Amp. & Stereo & mAP & cAP \\
\midrule
\multicolumn{8}{@{}l}{Ours, own (chain test), block S9} \\
\quad 0 & .986 & .967 & .968 & .891 & .861 & .935 & .90 \\
\quad 0.25 & .968 & .959 & .970 & .879 & .869 & .929 & .88 \\
\quad 0.5 & .956 & .937 & .944 & .822 & .871 & .906 & .84 \\
\quad 0.75 & .886 & .725 & .778 & .754 & .713 & .771 & .58 \\
\quad 1 & .777 & .592 & .149 & .266 & .114 & .380 & .01 \\
\quad \textcolor{gray}{chance} & \textcolor{gray}{.770} & \textcolor{gray}{.588} & \textcolor{gray}{.137} & \textcolor{gray}{.259} & \textcolor{gray}{.113} & \textcolor{gray}{.373} & \textcolor{gray}{0} \\
\midrule
\multicolumn{8}{@{}l}{\sonicmaster{}, other (chain test), block S13} \\
\quad 0 & .908 & .644 & .764 & .551 & .130 & .599 & .38 \\
\quad 0.25 & .887 & .596 & .713 & .503 & .078 & .556 & .30 \\
\quad 0.5 & .804 & .618 & .441 & .362 & .085 & .462 & .14 \\
\quad 0.75 & .933 & .631 & .349 & .303 & .102 & .464 & .22 \\
\quad 1 & .778 & .582 & .134 & .258 & .119 & .374 & .00 \\
\quad \textcolor{gray}{chance} & \textcolor{gray}{.770} & \textcolor{gray}{.588} & \textcolor{gray}{.137} & \textcolor{gray}{.259} & \textcolor{gray}{.113} & \textcolor{gray}{.373} & \textcolor{gray}{0} \\
\midrule
\multicolumn{8}{@{}l}{\sonicmaster{}, own (\sonicmaster{} test), block S15} \\
\quad 0 & .960 & .961 & .997 & .997 & .993 & .982 & .97 \\
\quad 0.25 & .953 & .953 & .998 & .994 & .999 & .979 & .96 \\
\quad 0.5 & .930 & .929 & .997 & .977 & .997 & .966 & .94 \\
\quad 0.75 & .832 & .739 & .985 & .885 & .983 & .885 & .81 \\
\quad 1 & .597 & .246 & .372 & .263 & .186 & .333 & .01 \\
\quad \textcolor{gray}{chance} & \textcolor{gray}{.584} & \textcolor{gray}{.235} & \textcolor{gray}{.382} & \textcolor{gray}{.286} & \textcolor{gray}{.149} & \textcolor{gray}{.327} & \textcolor{gray}{0} \\
\midrule
\multicolumn{8}{@{}l}{Ours, other (\sonicmaster{} test), block S12} \\
\quad 0 & .832 & .539 & .956 & .683 & .850 & .772 & .66 \\
\quad 0.25 & .830 & .415 & .961 & .697 & .837 & .748 & .63 \\
\quad 0.5 & .829 & .313 & .898 & .694 & .706 & .688 & .55 \\
\quad 0.75 & .739 & .267 & .792 & .569 & .230 & .520 & .31 \\
\quad 1 & .584 & .238 & .381 & .284 & .180 & .333 & .01 \\
\quad \textcolor{gray}{chance} & \textcolor{gray}{.584} & \textcolor{gray}{.235} & \textcolor{gray}{.382} & \textcolor{gray}{.286} & \textcolor{gray}{.149} & \textcolor{gray}{.327} & \textcolor{gray}{0} \\
\bottomrule
\end{tabular}
\end{table}

\subsection{Limitations of the probing analysis}
\label{app:probe-limits}

First, a probe shows that information can be read linearly, not that the model relies on it; showing use would need an intervention, for example removing the probe direction and measuring the change in the output.
Second, each pair changes the model weights, the probe's training data and the label map together, so the comparison is between training corpora, the variable this paper changes; fitting probes for both models on both corpora would separate the weights from the probe data.
Third, each probe is fit once (seed 0), so we report no error bars.
Fourth, features are averaged over the clip, so the probes see whether a degradation is present, not when.
Fifth, five of our 24 degradation types have no \sonicmaster group and are left out of the labels.
\providecommand{\prism}{\textsc{Prism}}
\providecommand{\wild}{\textsc{Wild}}
\providecommand{\compound}{\textsc{Compound}}
\providecommand{\smonly}{\textsc{SonicMaster}-only}
\providecommand{\pending}[1]{\textbf{[#1]}}
\newif\iflisteningstudy

\begingroup

\section{Additional analyses}
\label{app:rebuttal}

Intervals in this appendix are paired 95\% percentile bootstrap intervals over rows or tracks
(10{,}000 resamples, seed 0).

\iflisteningstudy
\subsection{Loudness-matched listening study on \wild}
\label{app:listen2}

We ran a second listening study on 24 \wild{} tracks: the five items of
Section~\ref{sec:listening} and 19 drawn uniformly at random (seed 2027) from the remaining
tracks, excluding those used as examples on the project page. Each track was presented in four
versions: the unprocessed input, \prism, \prism{} w/o MPO and SonicMaster, all normalised to
$-23$\,LUFS (ITU-R BS.1770). Listeners rated the four versions of a track on one screen from 0 to
100. Labels, track order and version order were randomised per listener, and one track was repeated
as a consistency check. We fixed three comparisons in advance, \prism{} against the input, against
SonicMaster and against \prism{} w/o MPO, and tested each with a Wilcoxon signed-rank test on
per-listener means with Holm correction.

\pending{PENDING: number and background of listeners; mean rating differences with 95\% intervals
and Holm-corrected $p$ for the three comparisons; consistency on the repeated track.}
\fi

\subsection{The five \wild{} items of the first listening study}
\label{app:five-items}

The listening study of Section~\ref{sec:listening} did not match loudness.
Table~\ref{tab:five-items} gives the votes per item with the loudness difference between the
SonicMaster and \prism{} outputs. SonicMaster received most votes on the two items where its output
was 1.7 and 2.5\,LU louder. The two systems tied where SonicMaster was 6.3\,LU louder, and \prism{}
received most votes on the two items where the outputs were within 1\,LU of each other.

\begin{table}[h]
\centering\small
\caption{The five \wild{} items of Table~\ref{tab:listening-items}: votes, and the difference in
integrated loudness between the SonicMaster and \prism{} outputs.}
\label{tab:five-items}
\begin{tabular}{lcc}
\toprule
Item & Votes AudioSR / SonicMaster / \prism{} & SonicMaster $-$ \prism{} loudness \\
\midrule
t11 & 1 / 4 / 5 & $-0.4$ LU \\
t12 & 2 / 6 / 2 & $+1.7$ LU \\
t13 & 2 / 4 / 4 & $+6.3$ LU \\
t14 & 2 / 6 / 2 & $+2.5$ LU \\
t15 & 1 / 1 / 8 & $+0.8$ LU \\
\bottomrule
\end{tabular}
\end{table}

\subsection{MPO without Audiobox preferences}
\label{app:mpo-fidelity}

For Table~\ref{tab:wild-matched} we retrain MPO from \prism{} w/o MPO with the configuration of
Section~\ref{sec:mpo} and Appendix~\ref{app:mpo}, on preferences that
Audiobox does not set. \emph{mel-SSIM agrees} uses the 2{,}778 pairs for which mel-SSIM to the
reference alone selects the same preferred and rejected outputs as the combined ranking (four
epochs, 692 steps). \emph{mel-SSIM only} uses all 10{,}000 candidate sets, with the preferred and
rejected outputs chosen by mel-SSIM alone (2{,}500 steps).

Both variants also improve fidelity on \compound{} test. Relative to \prism{} w/o MPO, mel-SSIM
changes by $+0.0010$ [0.0006, 0.0015] and LSD by $-0.071$\,dB [$-0.100$, $-0.042$] for
\emph{mel-SSIM agrees}, and by $+0.0015$ [0.0011, 0.0020] and $-0.193$\,dB [$-0.227$, $-0.159$] for
\emph{mel-SSIM only}, against $+0.0014$ and $-0.177$\,dB for the original MPO. Pass-through mel-SSIM
is 0.9798 and 0.9770, against 0.9770 for the original MPO.

\subsection{Sources of the corpus gain}
\label{app:corpus-sources}

The margin is the mel-SSIM gain of \prism{} w/o MPO minus that of \smonly, the same architecture
trained further on the SonicMaster corpus. We compute it on the 738 random chains of \compound{}
validation and test, where depth and types are drawn independently
(Table~\ref{tab:depth-types}).

\begin{table}[h]
\centering\small
\caption{Margin by chain depth, over all random chains and over chains that use only SonicMaster's
types (SM types).}
\label{tab:depth-types}
\begin{tabular}{rcccc}
\toprule
Depth & $n$ & Margin & $n$, SM types & Margin, SM types \\
\midrule
1 & 155 & $+0.078$ [0.067, 0.088] & 95 & $+0.068$ [0.056, 0.081] \\
2 & 143 & $+0.075$ [0.065, 0.085] & 62 & $+0.079$ [0.064, 0.095] \\
3 & 140 & $+0.073$ [0.062, 0.084] & 38 & $+0.076$ [0.056, 0.095] \\
4 & 159 & $+0.072$ [0.064, 0.082] & 29 & $+0.081$ [0.061, 0.099] \\
5 & 141 & $+0.075$ [0.063, 0.086] & 6 & -- \\
\bottomrule
\end{tabular}
\end{table}

The advantage is present at depth one, where there is no order, and on SonicMaster's own types. At
fixed depth, each additional type absent from SonicMaster
(Table~\ref{tab:families}) changes the margin by only $+0.003$ [$-0.004$, $+0.010$].
Chain order does not explain it either: on \compound{} test, \prism's mel-SSIM gain is $+0.132$
[0.125, 0.139] on the 466 examples from scenarios that cross the stage order of random chains
(Table~\ref{tab:scenarios}) and $+0.133$ [0.126, 0.140] on the 456 from scenarios that follow
it. No single factor of the new corpus accounts for the advantage, which points to how the corpus
parameterises and renders each degradation. A retraining ablation of chain order with types,
severity and depth held fixed would require re-rendering the corpus and is left to future work.

\endgroup
\end{document}